%% file: main.tex
\documentclass[11pt]{article}
\usepackage[a4paper, width = 160mm, top = 35mm, bottom = 30mm, bindingoffset = 0mm]{geometry}
\usepackage{setspace}
\usepackage{amsfonts,amssymb,graphics,epsfig,verbatim,bm,latexsym,amsmath,amsthm,url,amsbsy,multirow,rotating,enumerate,graphicx,pgf,tikz,subfigure,color,xcolor,lscape, mathtools, float}

\usetikzlibrary{fit}
\usepackage{tikz-cd}
\usepackage{bbm}
\usepackage{natbib}
\usepackage{hyperref}
\usepackage[section]{placeins}
\usetikzlibrary{positioning}
\usetikzlibrary{calc} %

\usepackage{enumitem}
\usepackage{cleveref}
\usepackage{booktabs}
\usepackage{siunitx} %
\usepackage{authblk}
\usepackage{dsfont}
\usepackage{physics}
\usepackage{comment}

\input{commands}

\DeclareMathOperator{\ind}{\perp\!\!\!\!\perp}

\usepackage{listings}
\makeatletter

\newtheorem{definition}{Definition}
\newtheorem{theorem}{Theorem}
\newtheorem{proposition}{Proposition}

\newtheorem*{remarks}{Remarks}
\newtheorem{example}{Example}

\newtheorem{lemma}{Lemma}

\title{Invariant Distributional Prediction: \\ A Generative Approach under Exogenous Shifts}
\author[1]{Anastasiia Holovchak\thanks{Address for correspondence: Anastasiia Holovchak, Seminar f\"ur Statistik, Department of Mathematics, ETH Z\"urich, R\"amistrasse 101, 8092 Z\"urich, Switzerland. \href{mailto:anastasiia.holovchak@stat.math.ethz.ch}{anastasiia.holovchak@stat.math.ethz.ch}}}
\author[{}{}]{Sorawit Saengkyongam\thanks{Work done while at ETH Z\"urich. Now at Apple.}}
\author[2]{Nicolai Meinshausen}
\author[2]{Xinwei Shen}
\author[3]{Nicola Gnecco\thanks{Most of the work was done while at Imperial College London.}}

\affil[1]{Seminar f\"ur Statistik, ETH Z\"urich}
\affil[2]{Department of Statistics, University of Washington}
\affil[3]{Faculty of Informatics, Universit\`a della Svizzera italiana}
\date{\today}

\begin{document}

\maketitle

\begin{abstract}

We study prediction under distribution shifts induced by an exogenous variable, which is observed during training time but unavailable at test time. Under hidden confounding, such shifts change both the marginal distribution of the covariates and the conditional distribution of the target given the covariates, causing predictors optimized for the training distribution to generalize poorly. In this setting, our aim is to learn a stable predictor even when the structural outcome function is not identifiable. We propose InvDIV, an invariant extension of the distributional instrumental variable (DIV) method. InvDIV is a generative algorithm that learns a predictive distribution of the target that is stable across admissible shifts. We further introduce a regularisation procedure that, under suitable conditions, selects the most predictive model among population-optimal solutions. This distributional perspective allows us to compute different predictive targets, such as means and quantiles, as functionals of a single fitted model. Under specific assumptions on the data-generating process and the model class, we show that the induced mean and quantile predictors have invariant residual distributions across admissible shifts. We study the performance of InvDIV in simulations, apply it to a biosignal data set, and provide an implementation in \texttt{R}.
\end{abstract}

\section{Introduction} \label{sec:intro}

Predictive models are often trained and deployed under different conditions. One important source of such distribution shift arises when the covariates are influenced by an exogenous variable, such as the experimental setting, acquisition protocol, study site, or another, possibly continuous, contextual factor. Such a variable may be observed during training but unavailable at deployment, preventing it from being used directly for prediction.

Changes in the environment can induce shifts in the distribution of the covariates. Such shifts need not affect prediction if the conditional distribution of \(Y \! \mid \! X\) remains unchanged. However, when \(X\) and \(Y\) share latent sources of variation, changes in the distribution of the environment can also alter \(Y \! \mid \! X\). In this case, \(Z\) affects \(X\), while latent variables influence both \(X\) and \(Y\); changing \(P_Z\) therefore changes how the latent variation is represented in \(X\), even though the structural mechanism generating \(Y\) remains fixed. Consequently, predictors optimized for the training distribution may generalize poorly across environments.

This work studies prediction in precisely this regime. We consider a structural model in which an exogenous variable \(Z\) affects the covariates through a potentially nonlinear mechanism, while the outcome \(Y\) depends on \(X\) through a potentially nonlinear function and a noise term that may be dependent on the latent noise driving \(X\). Changes in the marginal distribution of \(Z\) induce a family of test distributions, while the structural mechanisms and latent-noise distribution remain fixed. The variable \(Z\) is observed during training time but unavailable at test time.

We propose a generative, distributional approach for prediction under environment shifts that targets stability at the level of the residual distribution. The method learns a single test time predictive distribution for \(Y\) from which loss-specific predictors can be obtained as functionals. In particular, its mean and quantile functionals yield predictors whose residual distributions, under suitable assumptions, remain invariant across admissible environment shifts, without requiring separate models for different predictive targets.

Our contributions are as follows:
\begin{itemize}[leftmargin=2em]
    \item We develop InvDIV, a two-step generative algorithm that outputs a test time predictive distribution $\Pi^{Y \mid X}$ from which different predictive targets can then be obtained.
    Within the class of population-optimal InvDIV solutions, we propose a regularisation procedure to select the most predictive one. 

    \item 
    Under specific assumptions, we prove residual distribution invariance of the induced mean and quantile predictors across admissible environment shifts. We further derive a sufficient condition under which InvDIV outperforms population engression.

    \item We demonstrate empirically, through simulations and a real-world biosignal application, that InvDIV yields stable predictive performance across environment shifts and compares favorably with existing baselines. We also provide an implementation in \texttt{R}.
\end{itemize}

\subsection{Related Work and Preliminaries}\label{subsec:related_work}

A central idea in causal modelling is that structural mechanisms remain stable
under interventions that do not directly alter them, a principle commonly
referred to as autonomy or modularity \citep{haavelmo1944,pearl2009}. This invariance principle has been exploited statistically for causal identification \citep{peters2016causal} and, subsequently, for prediction across heterogeneous environments and domains \citep{rojascarulla2018invariant,magliacane2018domainadaptation}. Related work
on distributionally robust prediction, such as anchor regression \citep{rothenhausler2021anchor}, further connects causal structure with predictive robustness under intervention-induced shifts. Building on these ideas, \citet{christiansen2022} formalize distribution generalization by specifying a class of interventions, and hence a family of possible test distributions, and studying when predictors that generalize across this family can be identified from the training distribution.

Within this literature, several approaches are particularly relevant to our setting. NILE \citep{christiansen2022} addresses distribution generalization in nonlinear IV models by combining nonlinear estimation on the observed covariate support with explicit linear-extrapolation assumptions beyond that support. Boosted control functions (BCF) \citep{gnecco2023boosted} study prediction under exogenous shifts in confounded models with a potentially nonlinear and underidentified outcome mechanism, while assuming a linear relationship between the exogenous variable \(Z\) and the covariates \(X\). They construct an identifiable strongly invariant predictive target that is worst-case optimal over the considered class of shifts; we discuss their relation to InvDIV in more detail below. HSIC-X \citep{saengkyongam2022exploiting} instead exploits the independence restriction
\(
Z\ind\bigl(Y-f(X)\bigr)
\) 
by minimizing a kernel-based measure of dependence between \(Z\) and the residuals. Its penalized variant, HSIC-X-pen, additionally incorporates a prediction loss to favor predictive solutions while retaining the independence-based invariance criterion. Distributional anchor regression \citep{kook2022} extends anchor regression to conditional transformation models. Among distributional approaches, invariant probabilistic prediction (IPP) \citep{henzi2025ipp} targets a minimal constant scoring rule across discrete training environments. In addition, \citet{henzi2025ipp} show that for arbitrary environment shifts, there is no invariant probabilistic prediction. 

Related nonparametric IV methods are primarily identification-oriented: under an exclusion restriction for \(Z\), they recover structural functions from conditional moment restrictions, typically under completeness-type conditions and through an ill-posed inverse problem \citep[e.g.,][]{newey2003nonparametricIV,hartford2017deepIV,singh2019kiv}. In contrast, the distribution-generalization methods above focus directly on predictive stability under shifts in the environment, rather than solely on identification of a structural function.

Methodologically, our approach builds most directly on the Distributional Instrumental Variable (DIV) method of \citet{holovchak2026div}, which uses generative distributional modelling in nonlinear IV settings to estimate the full interventional distribution of the outcome. InvDIV adopts this distributional perspective but targets prediction under environment shifts rather than identification of the interventional distribution. In contrast to HSIC-X-pen, InvDIV learns a test time full predictive distribution, from which different predictive targets can be obtained as functionals of the
single fitted model. In contrast to IPP, it differs in the assumptions and target of inference. First, InvDIV does not require discrete environments. Second, instead of targeting invariance at the level of the scoring rule, InvDIV targets invariance at the level of the residual distribution of its mean and quantile predictors.

\paragraph{Relation to control-function approaches.}
Control-function methods \citep{ng1995control,newey1999control} address endogeneity in triangular models by extracting from the first-step relation between \(X\) and \(Z\) a control variable \(V\) that captures the endogenous variation in \(X\), and then conditioning on \(V\) in the outcome model. For example, if \(X=\pi(Z)+V\) and \(Y=f_0(X)+\varepsilon\) with \((V,\varepsilon)\ind Z\), then, given \(V\), \(X\) varies only through \(Z\), so that \(\varepsilon\ind X\mid V\). \citet{imbens2009noadditivity} extend this idea to outcome models that are not additive in the noise: for a scalar covariate that is strictly increasing in a scalar first-step noise, they use the conditional distribution function \(V=F_{X\mid Z}(X\mid Z)\) as control variable and recover structural quantities by integrating over the marginal distribution of \(V\), as in the average structural function of \citet{blundell2003endogeneity}. \citet{kasy2016} shows that the validity of such control variables relies on strong restrictions on the first stage, in particular when \(X\) is multivariate. More recently, generative approaches learn a control variable that is independent of \(Z\) using neural networks \citep{puli2020gcfn}.

InvDIV can be viewed as a distributional and generative version of this construction. It learns a control variable that is independent of \(Z\) from the conditional distribution of \(X \! \mid \! Z\), uses it as an additional input to a generative model for the outcome, and obtains its test time predictive distribution by sampling the control variable from its marginal distribution. Classical control-function approaches target the structural function quantities under a common-support condition \citep[Assumption 2]{imbens2009noadditivity}. We target instead the invariant most predictive function under an additive restriction on the outcome model. We do not make a common-support assumption, and do not require the structural function to be identified. We further describe the connection to classical control-function approaches after Theorem~\ref{thm:invariance}.

BCF considers the model $X = M Z + V$, $Y = f(X) + \gamma(V) + \varepsilon$, where the matrix $M$ denotes the directions of the shifts in $X$ induced by $Z$. In the first stage, a control variable is estimated from the residuals $V = X - MZ$. In the second stage, the conditional expectation $\mathbb{E}[Y \mid X, V]$ targets $f(X) + \gamma(V)$. In the third stage, the predictions  $f(X)$ are ``boosted'' by $\mathbb{E}[Y - f(X) \mid R^\top X]$, which fits the remaining signal using directions $R$ that are orthogonal to the shifts $M$. InvDIV differs from BCF in three respects. First, the first stage may be nonlinear and need not be additive in the latent noise. Second, the second stage is a conditional generator rather than a regression function, so that mean and quantile predictors are obtained from the same fitted model; under the structural assumptions of Section~\ref{sec:invariance_guarantees}, the induced mean predictor has the same form as the BCF predictor. Third, the non-identified part of the outcome model is resolved by a masking regularisation (Section~\ref{subsec:most_pred}), which plays a role analogous to the boosting step of BCF.

\paragraph{Distributional regression and proper scoring rules.}
Our approach builds on flexible generative modelling of conditional distributions using proper scoring rules. In particular, we use the distributional regression framework of engression
\citep{shen2024engression}, which fits a conditional generator using the energy score \citep{gneiting2007scoring}. Given a predictive distribution \(P\) and an observation \(y\), the energy
score is
\[
S(P,y)
=
\frac12\,\mathbb E\|U-U'\|
-
\mathbb E\|U-y\|,
\]
where \(U,U'\stackrel{\mathrm{i.i.d.}}{\sim}P\). Higher values indicate better
distributional fit. Under finite first moments, the energy score is strictly
proper \citep{szekely2003statistics,gneiting2007scoring}, meaning that the true
distribution uniquely maximizes its expected value.

In the conditional setting, a generator \(g(x,\varepsilon)\), with exogenous
noise \(\varepsilon\), defines a predictive distribution for \(Y \! \mid \! X \! = \! x\)
through the distribution of \(g(x,\varepsilon)\). Engression estimates \(g\)
by minimizing the negative conditional energy score, yielding the population
objective
\[
g^\star \in \argmin_g
\left\{
\mathbb E\!\left[\|Y-g(X,\varepsilon)\|\right]
-\frac12
\mathbb E\!\left[
\|g(X,\varepsilon)-g(X,\varepsilon')\|
\right]
\right\},
\]
where \(\varepsilon,\varepsilon'\) are i.i.d.\ noise variables independent of
\((X,Y)\). Under correct specification and suitable moment conditions, the
induced conditional distribution recovers \(P^{Y\mid X}\)
\citep[Proposition~1]{shen2024engression}.

We use this distributional regression framework as a building block, with the specific goal of constructing a test time predictive distribution that supports stable prediction across admissible environment shifts when \(Z\) is unavailable at test time.

\subsection{Basic Definitions and Notation}
For a vector \(x\in\mathbb R^d\), let \(\|x\|\) denote the Euclidean norm. For a real-valued random variable \(X\) and \(\tau\in(0,1)\), we define its \(\tau\)-quantile by
\(
Q_\tau(X)
\coloneqq
\inf\left\{
t\in\mathbb R:
\mathbb P(X\le t)\ge\tau
\right\},
\)
and often write \(Q_\tau^X\) as a shorthand. For two random variables \(X\) and \(X'\) with
the same distribution, we write \(X\eqdist X'\). If \(X\) has distribution
\(P\), we write \(X\sim P\). Equalities of conditional distributions are understood in terms of regular conditional distributions: 
given random variables $X$ and $Z$, 
\(
(X\mid Z=z)\eqdist(X'\mid Z=z)
\)
is understood to hold for \(P_Z\)-a.e. \(z\). We write \(\Phi\) for the standard normal cumulative distribution function. For a random vector \(X \in \mathbb R^q\), its support \(\supp(X)\) is the set of all \(x\in\mathbb R^q\) such that every open neighbourhood of \(x\) has positive probability.

\section{Setting and Motivating Theory} \label{sec:setting}

We consider the problem of predicting a real-valued outcome \(Y\in\mathbb R\) from covariates \(X\in\mathbb R^d\) when the data distribution may differ between training and testing environments. Environments are indexed by an exogenous variable \(Z\), which is observed during training but unavailable at test time. We first introduce the structural model and the induced class of environment-dependent distributions, and then motivate residual invariance as a stability criterion for prediction under such shifts.

\subsection{Structural Model}

Let \(P_{\mathrm{tr}}\) denote the joint distribution of the observable variables \((X,Y,Z)\) in the training environment. We assume that \((X,Y,Z)\sim P_{\mathrm{tr}}\) arises from the structural equations
\begin{equation}\label{eq:IV_model}
\begin{aligned}
    X &\coloneqq g_0(Z,\eta), \\
    Y &\coloneqq f_0(X)+\varepsilon,
\end{aligned}
\end{equation}
where \(Z\in\mathbb R^q\) is exogenous and independent of the noise variables \((\eta,\varepsilon)\), with \(\eta\in\mathbb R^d\) and \(\varepsilon\in\mathbb R\). The latent noise \(\eta\) is assumed to be absolutely continuous, while \(\eta\) and \(\varepsilon\) may be statistically dependent, allowing for unobserved confounding between \(X\) and \(Y\). The structural functions \(g_0\) and \(f_0\) may be nonlinear.

Throughout this work, we assume that \(Z\) has no direct effect on \(Y\), but this assumption can be relaxed. A direct effect \(\kappa(Z)\) is covered whenever \(\kappa(Z)=a(X)+b(\eta)\) almost surely for measurable functions \(a\) and \(b\), since then \(Y=(f_0+a)(X)+\varepsilon+b(\eta)\) is again of the form~\eqref{eq:IV_model}, with noise independent of \(Z\). This is a nonlinear analogue of the projectability condition used in anchor regression and BCF \citep{rothenhausler2021anchor,gnecco2023boosted}; for instance, it holds if \(X=\pi(Z)+\eta\) and \(\kappa=L\circ\pi\) for a linear map \(L\).

We refer to a marginal distribution of \(Z\) as an \emph{environment}, so that changes in the distribution of \(Z\) define different environments.
Through the structural equation for \(X\), such changes can induce shifts in the marginal distribution of \(X\). Because \(\eta\) and \(\varepsilon\) may be dependent, they can also shift the conditional distribution \(Y\mid X\), even though the structural mechanisms \(g_0\) and \(f_0\) and the joint distribution of \((\eta,\varepsilon)\) remain fixed across environments.

To formalize the class of admissible shifts, we keep the structural functions \(g_0\) and \(f_0\) and the joint distribution of \((\eta,\varepsilon)\) fixed, while allowing only the marginal distribution of \(Z\) to vary. Let \(\mathcal P^Z\) denote the
set of possible marginal distributions of \(Z\). For each \(Q\in\mathcal P^Z\), combining \(Z\sim Q\) with the fixed structural equations \eqref{eq:IV_model} and the fixed joint distribution of \((\eta,\varepsilon)\) induces a joint distribution \(P_Q^{(X,Y,Z)}\). We define
\[
\mathcal P \coloneqq \left\{ P_Q^{(X,Y,Z)} : Q\in\mathcal P^Z \right\}
\]
as the corresponding class of environment-dependent data distributions. 
In particular, the training distribution \(P_{\mathrm{tr}}\) corresponds to some \(Q_{\mathrm{tr}}\in\mathcal P^Z\), so that \(P_{\mathrm{tr}}=P_{Q_{\mathrm{tr}}}^{(X,Y,Z)}\).

\subsection{Risk and Residual Invariance}

Given a measurable function \(f:\mathbb{R}^d\to\mathbb{R}\) and a loss \(\ell:\mathbb{R}\times\mathbb{R}\to[0,\infty)\), we evaluate predictive performance under a distribution \(P\in\mathcal{P}\) using the population risk
\begin{equation} \label{eq:popul_risk}
R(P,f) \coloneqq \mathbb{E}_P\!\bigl[\ell(Y,f(X))\bigr].
\end{equation}
Important examples are the squared loss \(\ell(y,t)=(y-t)^2\), which is minimized by the conditional mean \(\mathbb E_P[Y \! \mid \! X]\) whenever the required moments are finite, and the pinball loss
\(
\ell_\tau(y,t) = \bigl(\tau-\mathbf 1\{y<t\}\bigr)(y-t),
\)
which is minimized by \(Q_\tau^{Y \! \mid \! X}\), which is the conditional \(\tau\)-quantile of \(Y \! \mid \! X\).

A function $f^\star$ minimizing \(f \mapsto R(P_{\mathrm{tr}},f)\) need not remain optimal across \(\mathcal P\). To see this, recall that changes in the distribution of \(Z\) alter the distribution of \(X\) and, due to confounding, of
\(Y\mid X\). Consequently, the distribution of the residual $Y - f^\star(X)$ may vary
across environments.

To formalize the predictive stability under such shifts, we consider functions whose residual distributions remain unchanged across the admissible environment class.

\begin{definition}[Residual invariance]\label{def:invariance}
For any measurable function \(f\), let \(P^{Y-f(X)}\) denote the distribution of the residual \(Y-f(X)\) under \(P\in\mathcal P\). We call \(f\) invariant with respect to \(\mathcal P\) if
\begin{equation}\label{eq:invariance_def}
P_{\mathrm{tr}}^{Y-f(X)} = P^{Y-f(X)}, \qquad \forall P\in\mathcal P.
\end{equation}
\end{definition}
Residual invariance is stronger than equality of residual means or other selected moments, as it requires equality of the full residual distribution across environments. Consequently,
given an invariant function $f$ and a loss function $(y, t) \mapsto \ell(y, t)$, the 
distribution of the loss $\ell(Y, f(X))$ is also invariant across environments,
if the loss depends on \((Y, f(X))\) only through the residual \(Y-f(X)\) (e.g.,  squared or pinball loss). Whenever the 
expectation $\mathbb{E}_{P_{\mathrm{tr}}}\!\bigl[\ell(Y,f(X))\bigr]$
is finite, the population risk $R(P, f)$ is constant over \(P\in\mathcal P\).

Definition~\ref{def:invariance} is a suitable notion of invariance for the additive outcome model \eqref{eq:IV_model} since it is based on the residuals' distribution. In more general outcome models, alternative notions of invariance may be preferable; for example \citet{kook2022} formulate distributional invariance through score residuals in distributional anchor regression.
Within the structural causal model~\eqref{eq:IV_model}, an example of residual-invariant function is the structural function \(f_0\), since \(Y-f_0(X)=\varepsilon,\) and the distribution of \(\varepsilon\) is unchanged across environments. When the training distribution $P_\mathrm{tr}$ does not identify $f_0$,  however, multiple residual-invariant functions may exist (see, e.g. \citet{rojascarulla2018invariant, buhlmann2020invariance, christiansen2022, gnecco2023boosted}), and we denote the set of such functions by
\begin{equation}\label{eq:invar_set}
\mathcal I \coloneqq
\left\{ f : f \text{ satisfies \eqref{eq:invariance_def} with respect to } \mathcal P \right\}.
\end{equation}
Since \(\mathcal I\) may contain multiple functions, we consider predictiveness as an additional criterion for selecting among residual-invariant functions.

The next section introduces a two-step generative model that constructs a predictive distribution \(\Pi^{Y\mid X}\), which need not coincide with \(P_{\mathrm{tr}}^{Y\mid X}\). Under additional assumptions, its mean and quantile functionals satisfy the residual invariance property in Definition~\ref{def:invariance}.

\section{InvDIV Method}\label{sec:InvDIV_method}

Our method's goal is to learn a test time predictive distribution $\Pi^{Y \mid X}$ from \(X\) to \(Y\) that supports stable prediction under environment shifts, even though \(Z\) is unavailable at test time.
Formally, $\Pi^{Y \mid X}$ is defined as a Markov kernel from $(\mathbb{R}^d, \mathcal{B}_d)$ to $(\mathbb{R}, \mathcal{B})$\footnote{For fixed $x \in \mathbb{R}^d$, $A \mapsto \Pi^{Y \mid X = x}(A)$ is a probability measure on $\mathcal{B}$; for fixed $A \in \mathcal{B}$, $x \mapsto \Pi^{Y \mid X = x}(A)$ is $\mathcal{B}_d$-measurable.} and does not necessarily coincide with the observational conditional distribution $P_{\mathrm{tr}}^{Y \mid X}$.
Different predictive targets can be obtained as functionals of $\Pi^{Y \mid X}$; in particular, we consider its mean and quantile functionals. Our generative construction is designed so that these induced functions satisfy the residual invariance requirement, while an additional regularisation mechanism encourages predictiveness under the test time construction.

\subsection{Generative and Distributional Objective} \label{subsec:invdiv}

In the first step, we estimate the conditional distribution of \(X \! \mid \! Z\). Since \(\eta\) is absolutely continuous and independent of \(Z\), it can be represented as
\(
\eta=h_X(e)
\) a.s.
for some measurable map \(h_X\) and \(e\sim\norm(0,I_d)\) independent of \(Z\). Hence the structural equation for \(X\) can be written as
\(
X=g_0\bigl(Z,h_X(e)\bigr)
\) a.s.
We consider a flexible parametric class \(\mathcal G\) of conditional generators for \(X \! \mid \! Z\) and define the first-step population solution by
\begin{equation}\label{eq:twostep_div1}
\widetilde g \in \argmin_{g\in\mathcal G}
\mathbb E\!\left[ \|X-g(Z,\varepsilon_X)\| - \frac12 \|g(Z,\varepsilon_X)-g(Z,\varepsilon_X')\| \right],
\end{equation}
where \(\varepsilon_X,\varepsilon_X'\stackrel{\mathrm{i.i.d.}}{\sim}\norm(0,I_d)\) are exogenous noise variables independent of \((X,Z)\).

In the second step, we model the conditional distribution of \(Y \! \mid \! (X,Z)\) using an auxiliary latent variable, which plays the role of a stochastic control function \citep{ng1995control, newey1999control}. Given functions $h \in \mathcal{H}$ and $f \in \mathcal{F}$, where $\mathcal H$ and $\mathcal F$ are flexible parametric classes, define
\[
V\coloneqq h(X,Z),
\qquad
V^{\widetilde g}\coloneqq h\bigl(\widetilde g(Z,\varepsilon_X),Z\bigr),
\qquad 
\widehat Y\coloneqq f\bigl(X,V,\varepsilon_Y\bigr),
\]
with \(\varepsilon_X\) and \(\varepsilon_Y\) independent exogenous noise variables. The representation \(V^{\widetilde g}\) is computed using covariates generated by the first-step model, whereas \(\widehat Y\) uses the representation \(V\)
of the observed covariates. Under correct first-step specification, these two representations have the same conditional distribution given \(Z\).

The second-step objective combines conditional distribution matching of \(\widehat Y \! \mid \! (X,Z)\) to \(Y \! \mid \! (X,Z)\) with a loss encouraging independence of the representation from \(Z\). The conditional distribution \(Y \! \mid \! (X,Z)\) is learned using a standard distributional regression objective. To encourage \(V\ind Z\), we match the conditional distribution \(V^{\widetilde g}\mid Z=z\) to a fixed reference distribution for \(P_{\mathrm{tr}}^Z\)-almost every \(z\). Under correct specification, this ensures that \(V\ind Z\) at the population optimum.

Then we define the second-step solution as
\begin{equation}\label{eq:twostep_div2}
\begin{aligned}
(\widetilde h,\widetilde f) \in
\argmin_{f\in\mathcal F,\,h\in\mathcal H}
\bigg\{ \mathbb E\bigg[ \|Y-\widehat Y\|
-\frac12\|\widehat Y-\widehat Y'\| \bigg] +
\mathbb E\bigg[ \|V_0-V^{\widetilde g}\| -\frac12\|V^{\widetilde g}-{V^{\widetilde g}}'\| \bigg] \bigg\}.
\end{aligned}
\end{equation}
In the first term, \(\widehat Y=f(X,h(X,Z),\varepsilon_Y)\) and \(\widehat Y'=f(X,h(X,Z),\varepsilon_Y')\), where \(\varepsilon_Y,\varepsilon_Y' \stackrel{\mathrm{i.i.d.}}{\sim} \norm(0,I)\). In the second term, \(V^{\widetilde g}=h(\widetilde g(Z,\varepsilon_X),Z)\) and \({V^{\widetilde g}}'=h(\widetilde g(Z,\varepsilon_X'),Z)\), where \(\varepsilon_X,\varepsilon_X' \stackrel{\mathrm{i.i.d.}}{\sim} \norm(0,I_d)\), while \(V_0\) is sampled independently from the fixed reference distribution \(\norm(0,I_d)\).

\begin{proposition} \label{prop:popul_sol}
Under correct specification, any population solution \((\widetilde g,\widetilde h,\widetilde f)\) of \eqref{eq:twostep_div1} and \eqref{eq:twostep_div2} satisfies
\begin{align*}
\bigl(\widetilde g(Z,\varepsilon_X)\mid Z=z\bigr)
&\eqdist
(X\mid Z=z),\ \text{for }P_{\mathrm{tr}}^Z\text{-a.e. } z,\\
\bigl(
\widetilde f(X,\widetilde V,\varepsilon_Y)
\mid X=x,Z=z
\bigr)
&\eqdist
(Y\mid X=x,Z=z), \ \text{for }P_{\mathrm{tr}}^{(X,Z)}\text{-a.e. } (x, z),
\end{align*}
where $\widetilde V
\coloneqq
\widetilde h(X,Z)$, and $\widetilde V\sim
\norm(0,I_d)$, $
\widetilde V\ind Z$.
\end{proposition}

\subsection{Predictive Estimands and Test Time Evaluation}

At test time, \(Z\) is unavailable, so the learned representation \(\widetilde V=\widetilde h(X,Z)\) cannot be computed. However, under the assumptions of Section~\ref{sec:invariance_guarantees}, the fitted representation \(\widetilde V\) is almost surely a function of the latent noise \(\eta \ind Z\). Therefore, for a given covariate value \(x\), $\widetilde V$ can be replaced with an independent variable \(V_0 \sim \norm(0,I_d)\) to generate
\[
\widetilde Y(x)
\coloneqq
\widetilde f(x,V_0,\varepsilon_Y).
\]
We define the distribution of \(\widetilde Y(x)\) as the \textit{predictive distribution} $x \mapsto \Pi^{Y \mid X = x}$, which is obtained by fixing \(X=x\) in the fitted outcome generator and marginalizing over \(V_0\) and \(\varepsilon_Y\).  Due to hidden confounding between $X$ and $Y$, in general $\Pi^{Y \mid X} \neq P_{\mathrm{tr}}^{Y \mid X}$.

From the predictive distribution \(\Pi^{Y \mid X}\), one can obtain loss-specific prediction functions. For squared loss, we consider the predictive mean
\begin{equation}\label{eq:mean_invar_general}
\mu^\ast(x) \coloneqq \mathbb E\!\left[\widetilde Y(x)\right]
= \mathbb E_{V_0,\varepsilon_Y} \!\left[ \widetilde f(x,V_0,\varepsilon_Y) \right].
\end{equation}
For pinball loss at level \(\tau\in(0,1)\), we consider the predictive \(\tau\)-quantile
\begin{equation}\label{eq:quant_invar_general}
q_\tau^\ast(x) \coloneqq Q_\tau\!\left(\widetilde Y(x)\right).
\end{equation}

The invariance results in Section~\ref{sec:invariance_guarantees} are formulated for these induced functionals of the predictive distribution. 
Under the assumptions of Theorem~\ref{thm:invariance}, the residual distributions
\[
Y-\mu^*(X) \qquad \text{and} \qquad Y-q_\tau^*(X)
\]
remain invariant across admissible environment shifts. Consequently, whenever the corresponding expectations are finite, the squared loss and pinball loss risks are constant over \(P\in\mathcal P\). This motivates our empirical assessment of invariance through the stability of these risks across environments.

Invariance alone need not uniquely determine the predictive distribution $\Pi^{Y \mid X}$. We therefore also consider predictiveness at the distributional level. Section~\ref{subsec:most_pred} studies how the training objective can favor predictive solutions within the class of population-optimal InvDIV solutions.

\subsection{Low-dimensional Representations of High-Dimensional Inputs} \label{subsec:encoder}

In high-dimensional settings, directly using the raw variables \(Z\) and \(X\) as inputs to the generative networks may lead to unnecessarily complex models, particularly when their relevant dependence is driven by lower-dimensional structure. We therefore allow the different model components to use encoder maps
\[
\phi^Z:\mathcal Z\to\mathbb R^{r_Z},
\qquad
\phi^X:\mathcal X\to\mathbb R^{r_X},
\]
where \(\mathcal Z\) and \(\mathcal X\) denote the spaces in which \(Z\) and \(X\) take values.
The encoders may be chosen as identity maps, linear projections, nonlinear neural networks, or, for categorical variables, learned lookup embeddings.

With encoders, the model components may be parametrized as
\[
X = g\!\left(\phi^Z_g(Z),\varepsilon_X\right),
\]
and
\[
V = h\!\left(\phi^X_h(X),\phi^Z_h(Z)\right),
\qquad
Y = f\!\left(\phi^X_f(X),V,\varepsilon_Y\right).
\]
Different components may use different encoders. For example, modelling \(X\mid Z\) and computing \(V\) may require different encodings of \(Z\); similarly, the outcome model and the computation of \(V\) may use different encodings of \(X\).

Using encoders leaves the form of the population objectives unchanged, but modifies the effective model classes over which these objectives are optimized. When the relevant dependence on \(Z\) or \(X\) is low-dimensional, the encoders can reduce the effective input dimension and improve numerical stability. In particular, when shifts in \(X\) are driven by a low-dimensional function of a high-dimensional \(Z\), an encoder can help the first-step generator capture this structure before combining it with stochastic noise.

The theoretical results in Section~\ref{sec:invariance_guarantees} are stated for the unencoded formulation. Dimension-reducing encoders should therefore be viewed as a practical extension; the guarantees continue to apply only when the resulting effective parametrization preserves the structural assumptions required by the theory.

\subsection{Predictiveness and Regularisation}
\label{subsec:most_pred}

At test time, InvDIV constructs \(\Pi^{Y\mid X}\) by evaluating the outcome generator at \(X\) and an independently sampled \(V_0\). The second-step objective, however, evaluates it at \(X\) and \(\widetilde V=\widetilde h(X,Z)\). Population-optimal solutions can therefore match the same conditional distribution \(Y \! \mid \! (X,Z)\) while yielding different predictive distributions when \(V_0\) is sampled independently. The following example illustrates this non-uniqueness.

\begin{example}\label{ex:multiple_population_solutions}
Let 
\(Z,\eta_1,\eta_2 \stackrel{\mathrm{i.i.d.}}{\sim} \norm(0,1)\), and
\[
X_1=Z+\eta_1,
\qquad
X_2=\eta_2,
\qquad
Y=X_1+X_2+\eta_1.
\]
Consider the representation
\(
V=h(X,Z)=(X_1-Z,X_2)=(\eta_1,\eta_2).
\)
Then \(V\sim\norm(0,I_2)\) and \(V\ind Z\). For every
\(c\in\mathbb R\), define the outcome generator
\[
\widetilde f_c(x,v) \coloneqq x_1+v_1+(1-c)x_2+cv_2.
\]
On $P_{\mathrm{tr}}$, \(V_1=\eta_1\) and \(V_2=X_2=\eta_2\).
Therefore,
\(
\widetilde f_c(X,V) = X_1+\eta_1+(1-c)X_2+cX_2 = Y
\)
for every \(c\). Hence, all generators \(\widetilde f_c\) match \(Y \! \mid \! (X,Z)\) perfectly and attain the same second-step population objective. At test time, \(V\) is replaced by an independent draw from the reference distribution \(V_0\sim\norm(0,I_2)\), resulting in
\[
\widetilde f_c(x,V_0) = x_1+V_{0,1}+(1-c)x_2+cV_{0,2}.
\]
Thus, the objective is identical across \(c\), but the induced test time predictive distributions are not. Under the test time construction, the corresponding \(Y \! \mid \! X\) engression loss is
\[
\mathcal L_{\widetilde f_c}^{Y\mid X} = \sqrt{\frac{1+c^2}{\pi}},
\]
which is uniquely minimized at \(c=0\). Selecting by this loss therefore yields
\[
\widetilde f_0(x,v)=x_1+x_2+v_1,
\]
which uses \(x_2\) directly, rather than routing part of its contribution through \(V_2\), which is sampled independently at test time.
\end{example}

The example shows that solutions equivalent during training may induce different predictive distributions when \(V_0\) is drawn independently at test time. Masking addresses this ambiguity by occasionally replacing \(\widetilde h(X,Z)\) with an independent reference draw during training. Among solutions attaining the same InvDIV population objective, it favors those whose test time predictive distributions have a smaller \(Y \! \mid \! X\) energy loss. The following lemma shows that masking interpolates between the original \(Y \! \mid \! (X,Z)\) outcome loss and the \(Y \! \mid \! X\) energy loss of the test time predictive distribution.

\begin{lemma}[Masking as interpolation between conditional objectives]
\label{lemma:masking}

Let \(f\) and \(h\) be fixed candidate functions, and let \(V\coloneqq h(X,Z)\) denote the representation of the observed covariates. Let \(B\sim\mathrm{Bernoulli}(\alpha)\) be independent of \((X,V,Y)\), and let
\[ V_0,V_0' \stackrel{\mathrm{i.i.d.}}{\sim} \norm(0,I_d)
\]
be independent of \((X,V,Y,B)\). Define
\[
V_{\alpha}^{\mathrm m} \coloneqq \mathbbm{1}_{\{B=1\}}V_0 + \mathbbm{1}_{\{B=0\}}V,
\]
and
\[
V_{\alpha}^{\mathrm m\prime} \coloneqq \mathbbm{1}_{\{B=1\}}V_0' + \mathbbm{1}_{\{B=0\}}V.
\]

Let \(\varepsilon_Y,\varepsilon_Y'\) be i.i.d.\ noise variables, independent of all other random variables. Define the masked energy loss
\begin{equation}
\label{eq:loss_Vmask}
\begin{aligned}
\mathcal L_f^{\alpha\text{-mask}} \coloneqq
\mathbb E\bigg[
& \left\| Y-f(X,V_{\alpha}^{\mathrm m},\varepsilon_Y) \right\| -
\frac{1}{2} \left\| f(X,V_{\alpha}^{\mathrm m},\varepsilon_Y) - f(X,V_{\alpha}^{\mathrm m\prime},\varepsilon_Y') \right\|
\bigg].
\end{aligned}
\end{equation}

Define the \(Y \! \mid \! X\) energy loss induced by the test time predictive construction as
\begin{equation} \label{eq:loss_YX}
\begin{aligned}
\mathcal L_f^{Y\mid X} \coloneqq
\mathbb E\bigg[
& \left\| Y-f(X,V_0,\varepsilon_Y) \right\| -
\frac{1}{2} \left\| f(X,V_0,\varepsilon_Y) - f(X,V_0',\varepsilon_Y') \right\|
\bigg],
\end{aligned}
\end{equation}
and the conditional \(Y \! \mid \! (X,Z)\) energy loss as
\begin{equation}
\label{eq:loss_YXZ}
\begin{aligned}
\mathcal L_f^{Y\mid X,Z} \coloneqq
\mathbb E\bigg[ 
&
\left\| Y-f(X,V,\varepsilon_Y) \right\| -
\frac{1}{2} \left\| f(X,V,\varepsilon_Y) - f(X,V,\varepsilon_Y') \right\|
\bigg].
\end{aligned}
\end{equation}

Then
\[
\mathcal L_f^{\alpha\text{-mask}} = \alpha\,\mathcal L_f^{Y\mid X} + (1-\alpha)\,\mathcal L_f^{Y\mid X,Z}.
\]
\end{lemma}

Lemma~\ref{lemma:masking} shows that the masking probability \(\alpha\) interpolates between two existing approaches.
For \(\alpha=1\), the outcome generator never receives information from \(Z\); since \(V_0\) then acts as additional input noise, the outcome loss reduces to the engression objective for \(Y \! \mid \! X\) \citep{shen2024engression}. For \(\alpha=0\), the objective reduces to the unmasked InvDIV objective, which can be viewed as a two-step variant of DIV \citep{holovchak2026div}.

We are interested in small \(\alpha\), where masking should act only as a selection criterion. Lemma~\ref{lemma:masking} concerns the outcome component of the second-step objective; the following proposition characterizes the limit \(\alpha\downarrow0\) for the full objective, including the energy-score term that matches \(V \! \mid \! Z\) to the fixed reference distribution.

Let \(\theta\in\Theta\subset\mathbb R^p\) denote the joint parameters of the second-step functions \((f_\theta,h_\theta)\). Throughout this subsection, the fitted first-step generator \(\widetilde g\) is held fixed. We write
\[
V_\theta \coloneqq h_\theta(X,Z).
\]

Let \(\mathcal L^V(\theta)\) denote the energy-score loss in \eqref{eq:twostep_div2} used to match
\[
h_\theta\!\left(\widetilde g(Z,\varepsilon_X),Z\right)\mid Z
\]
to the fixed reference distribution.

For \(f=f_\theta\) and \(V=V_\theta\), define
\[
\mathcal L^{Y\mid X,Z}(\theta)
\coloneqq
\mathcal L_{f_\theta}^{Y\mid X,Z},
\qquad
\mathcal L^{Y\mid X}(\theta)
\coloneqq
\mathcal L_{f_\theta}^{Y\mid X},
\]
where the losses on the right-hand side are given in \eqref{eq:loss_YXZ} and \eqref{eq:loss_YX}, respectively.

We define the unmasked second-step InvDIV objective by
\[
\mathcal J^{Y\mid X,Z}(\theta)
\coloneqq
\mathcal L^V(\theta) + \mathcal L^{Y\mid X,Z}(\theta).
\]

By Lemma~\ref{lemma:masking}, the masked objective is
\[
\mathcal J^{\alpha\text{-mask}}(\theta)
\coloneqq
\mathcal L^V(\theta) + (1-\alpha)\mathcal L^{Y\mid X,Z}(\theta) + \alpha\mathcal L^{Y\mid X}(\theta).
\]

We next study its minimizers as \(\alpha\downarrow0\) under the following conditions.

\begin{enumerate}[label=(MP\arabic*)]

    \item
    The joint parameter space \(\Theta\) of \((f_\theta,h_\theta)\) is nonempty and compact. \label{ass:MP1}

    \item
    The functions
    \(
    \theta\mapsto\mathcal L^V(\theta), \
    \theta\mapsto\mathcal L^{Y\mid X,Z}(\theta), \
    \theta\mapsto\mathcal L^{Y\mid X}(\theta)
    \)
    are finite and continuous on \(\Theta\). \label{ass:MP2}

    \item The losses $\mathcal L^V$ and $\mathcal L^{Y\mid X,Z}$
admit a common population minimizer:
\[
\argmin_{\theta\in\Theta}\mathcal L^V(\theta)
\;\cap\; \argmin_{\theta\in\Theta}\mathcal L^{Y\mid X,Z}(\theta)
\neq\varnothing.
\] \label{ass:MP3}
\end{enumerate}

\begin{proposition}[Most predictive InvDIV solution] \label{prop:predictiveness}
Suppose Assumptions~\ref{ass:MP1}--\ref{ass:MP3} hold. For
\(\alpha\in(0,1)\), let
\[
\widehat\theta_\alpha \in \argmin_{\theta\in\Theta} \mathcal J^{\alpha\text{-mask}}(\theta).
\]
Then, for any sequence \(\alpha_n\downarrow0\), every limit point
\(\theta^\star\) of \((\widehat\theta_{\alpha_n})_{n\ge1}\) satisfies
\begin{enumerate}[label=(\roman*)]
    \item \(\theta^\star\in\Theta_0 \coloneqq \argmin_{\theta\in\Theta}\{\mathcal L^V(\theta)+\mathcal L^{Y\mid X,Z}(\theta)\}\), and
    \item \(\theta^\star \in \argmin_{\theta\in\Theta_0} \mathcal L^{Y\mid X}(\theta)\).
\end{enumerate}
\end{proposition}

Proposition~\ref{prop:predictiveness} shows that masking implements the selection of \(c\) in Example~\ref{ex:multiple_population_solutions}. As \(\alpha\downarrow0\), masking retains the solutions of the two-step DIV objective and uses the energy loss \(\mathcal L^{Y\mid X}\) only to select among them. \\

\begin{remarks}\ \
    \begin{enumerate}
        \item Assumption~\ref{ass:MP3} is non-vacuous. 
        In particular, under Assumptions~\ref{ass:D1}--\ref{ass:D2}, there exists a transformation $\widetilde{V} = \tilde{h}(X, Z)$ independent of $Z$ such that $(X, \widetilde{V})$ and $(X, Z)$ are equally predictive of $Y$.\footnote{That is \(P_{\mathrm{tr}}(Y\in A\mid X,\widetilde V)=P_{\mathrm{tr}}(Y\in A \! \mid \! X,Z)\) almost surely for every Borel set \(A\subseteq\mathbb R\).}
        Thus, for sufficiently expressive model classes, there exists a parameter choice \(\theta\in\Theta\) that simultaneously minimizes \(\mathcal L^V(\theta)\) and \(\mathcal L^{Y\mid X,Z}(\theta)\).

        \item In practice, we use a stochastic representation map \(h_\theta(x,z,s_t \cdot \varepsilon_h)\), where \(\varepsilon_h\) is standard Gaussian noise independent of \((X,Y,Z)\) and \(s_t\ge 0\) is a noise scale that decreases during training. At the start of training (\(s_t=1\)), the output of the map is largely driven by \(\varepsilon_h\), so the representation is approximately independent of \(Z\). During optimization, the outcome-matching loss encourages the representation to incorporate information needed to model \(Y \! \mid \! (X,Z)\), while the independence-enforcing loss encourages it to remain independent of \(Z\). We decrease \(s_t\) linearly to zero over the first half of the training epochs and keep \(s_t=0\) afterwards, so that the final representation \(\widetilde V=\widetilde h(X,Z,0)\) is deterministic, as in our theoretical analysis. Empirically, we observed that starting from a noise-driven representation improves optimization stability, whereas keeping the noise until the end of training makes \(\widetilde V\) largely noise-driven and hence less informative for modelling \(Y \! \mid \! (X,Z)\).

    \end{enumerate}
\end{remarks}

\paragraph{Choice of \(\alpha\) in practice.} Proposition~\ref{prop:predictiveness} concerns the limit \(\alpha\downarrow0\). A large \(\alpha\) puts weight on the non-invariant loss \(\mathcal L^{Y\mid X}\) and can move the solution away from \(\Theta_0\), whereas \(\alpha=0\) performs no selection within \(\Theta_0\). Since data from test environments are not available, \(\alpha\) cannot be tuned for the target risk directly. In our experiments, \(\alpha=0.01\) works well across settings, whereas a much smaller value increases the risk (Appendix~\ref{app:alpha}); we use \(\alpha=0.01\) as default.

\section{Invariance Guarantees} \label{sec:invariance_guarantees}

We now study the mean and quantile predictors induced by the test time predictive distribution \(\Pi^{Y \mid X}\) under changes in the environment. Under additional assumptions on the data-generating process and the InvDIV model class, we show that their residual distributions remain unchanged across admissible shifts. \\

Let \(\mathcal M\) denote the class of structural causal models of the form
\begin{equation}\label{eq:model_class}
\begin{aligned}
X_j &\coloneqq g_j(Z,\eta_{X_j}), \qquad j\in\{1,\ldots,d\},\\
Y &\coloneqq f_0(X)+\varepsilon,
\end{aligned}
\end{equation}
where \(Z\in\mathbb R^q\) is exogenous,
\(
\eta \coloneqq (\eta_{X_1},\ldots,\eta_{X_d})\in\mathbb R^d,
\)
\(
\varepsilon \in\mathbb R,
\)
and the joint noise vector \((\eta,\varepsilon)\) is independent of \(Z\).
The structural functions \(g_j:\mathbb R^{q+1}\to\mathbb R\) and \(f_0:\mathbb R^d\to\mathbb R\) are measurable. We write
\[
g_0(z,\eta) \coloneqq \bigl(g_1(z,\eta_{X_1}),\ldots, g_d(z,\eta_{X_d})\bigr),
\]
so that \(X=g_0(Z,\eta)\). Furthermore, we write
\(
Z\sim Q_Z,\quad (\eta,\varepsilon)\sim Q_{(\eta,\varepsilon)}.
\)
Across admissible environment shifts, only \(Q_Z\) may change, while \(Q_{(\eta, \varepsilon)}\) remains fixed.

We impose the following assumptions, grouped into conditions on the data-generating process and on the model class.

\paragraph{DGP assumptions.}
\begin{enumerate}[label=(\textit{D\arabic*})]
    \item For each \(j\in\{1,\ldots,d\}\) and \(P_{\mathrm{tr}}^Z\)-a.e. \(z\), the map \(\eta_{X_j}\mapsto g_j(z,\eta_{X_j})\) is strictly increasing and admits a measurable inverse on its range. \label{ass:D1}
    \item The latent noise vector $\eta=(\eta_{X_1},\ldots,\eta_{X_d})\in\mathbb R^d$ is
    absolutely continuous with respect to Lebesgue measure. \label{ass:D2}
    \item Every admissible test distribution $P\in\mathcal P$ satisfies $P^{(X,Z)} \ll P_{\mathrm{tr}}^{(X,Z)}$. \label{ass:D3}
\end{enumerate}

\paragraph{Method assumptions.}

\begin{enumerate}[label=(\textit{M\arabic*})]
 
\item The outcome-generator model class is post-additive: for every \(\theta\in\Theta\), there exist measurable functions \(m_\theta\) and \(\psi_\theta\) such that
\[
f_\theta(x,v,e) = m_\theta(x)+\psi_\theta(v,e)
\]
for all \(x\in\mathbb R^d\), \(v\in\mathbb R^d\), and \(e\in\mathbb R\). \label{ass:M1}
\item For \(P_{\mathrm{tr}}^Z\)-a.e.~\(z\), the map \(x\mapsto \widetilde h(x,z)\) is monotone triangular with respect to a fixed ordering of coordinates. Specifically, for each \(j\in\{1,\ldots,d\}\), the \(j\)-th component \(\bigl(\widetilde h(x,z)\bigr)_j\) depends only on \((x_1,\ldots,x_j,z)\) and, for every fixed \((x_1,\ldots,x_{j-1})\), is strictly increasing in \(x_j\). \label{ass:M2} 
\end{enumerate}

These assumptions play distinct roles in the theoretical results below. The DGP assumptions characterize the data-generating processes and admissible environment shifts, while the method assumptions restrict the structure of the learned outcome generator and representation map. We discuss these roles briefly before stating the main results. \\

\begin{remarks} \ \

\begin{enumerate}
    \item The additive outcome model
    \[
    Y=f_0(X)+\varepsilon
    \]
    is particularly natural for our residual-based notion of invariance, since the residual \(Y-f_0(X)\) directly isolates the outcome noise from the environment-dependent variation in \(X\). The InvDIV method itself is not restricted to additive outcome models; Section~\ref{sec:experiments} also considers a non-additive outcome mechanism, fitted with an unrestricted outcome generator.
    \item Assumption~\ref{ass:D3} restricts attention to admissible test distributions whose joint distribution of \((X,Z)\) is absolutely continuous with respect to the corresponding training distribution. This excludes support-extension regimes, which generally require additional extrapolation assumptions; see, for example, \citet{christiansen2022}.
    \item Assumption~\ref{ass:M2} restricts the representation map to be monotone triangular and injective for \(P_{\mathrm{tr}}^Z\)-almost every \(z\). Together with Assumption~\ref{ass:D1}, this ensures that the composition \(\eta\mapsto\widetilde h(g_0(z,\eta),z)\) is monotone triangular. By the absolute continuity of \(\eta\), uniqueness of the Knothe--Rosenblatt rearrangement then implies that, if \(\widetilde V \ind Z\), the learned representation can be expressed as a function of \(\eta\) alone. In practice, such maps can be parametrized flexibly using appropriately structured monotonic neural networks; see, for example, \citet{wehenkel2019monotonicNN}.
    \item Assumption~\ref{ass:M1} is required because, at test time, \(\widetilde V\) is replaced by an independent draw \(V_0\sim\norm(0,I_d)\). During training, the outcome generator is learned on \((X,\widetilde V)\sim P_{\mathrm{tr}}^{(X,\widetilde V)}\). At test time, it is evaluated at \((X,V_0)\sim P^X\otimes\norm(0,I_d)\) for \(P\in\mathcal P\). Without Assumption~\ref{ass:M1}, the outcome generator is in general not identified at such pairs. Alternatives to Assumption~\ref{ass:M1} are discussed after Theorem~\ref{thm:invariance}.
\end{enumerate}
\end{remarks}

The following result shows that independence of the learned representation from the environment forces it to be a function of the latent noise
 \(\eta\) alone.

\begin{lemma}[Representation of the invariant latent variable] \label{lemma:V_eta_general}
Suppose Assumptions~\ref{ass:D1}--\ref{ass:D2} and \ref{ass:M2} hold, and let
\(
\widetilde V=\widetilde h(X,Z).
\)
If \(\widetilde V \ind Z\) under $P_{\mathrm{tr}}$, then there exists an injective measurable map
\(
\bar h:\mathbb R^d\to\mathbb R^d
\)
such that
\[
\widetilde V =\bar h(\eta) \qquad\text{a.s.}\footnote{
Here, almost-sure equality is understood with respect to the underlying probability space carrying \((Z,\eta,\varepsilon)\), which induces the training distribution \(P_{\mathrm{tr}}^{(X,Y,Z)}\).}
\]
\end{lemma}
Lemma~\ref{lemma:V_eta_general} shows that \(\widetilde V=\bar h(\eta)\) almost surely under the training distribution.  By Assumptions~\ref{ass:D1} and \ref{ass:D3}, the identity \(\widetilde V=\bar h(\eta)\) extends to every admissible test distribution. Since the distribution of \(\eta\) remains unchanged across environments, \(\widetilde V\) also has the same distribution across environments.

In the following, we represent the outcome noise as \(\varepsilon=\zeta(\eta,\xi)\), where \(\zeta\) is measurable and \(\xi\) is independent of \((\eta,Z)\).\footnote{For instance, one may take \(\xi\sim\mathrm{Unif}(0,1)\) independently of \((\eta,Z)\) and let \(\zeta(\eta,\xi)\) be the conditional quantile representation of \(\varepsilon\) given \(\eta\).} This representation makes explicit the dependence between \(\varepsilon\) and the environment-invariant noise \(\eta\).

At test time, we replace \(\widetilde{V}\) with an independent copy \(V_0 \sim \norm(0, I_d)\). By Assumption~\ref{ass:M1}, the fitted outcome generator can be written as \(\widetilde f(x,v,e)=m(x)+\psi(v,e)\), and the predictive mean and quantiles defined in \eqref{eq:mean_invar_general} and \eqref{eq:quant_invar_general} take the form
\[
\begin{aligned}
\mu^*(x) &= m(x) + \mathbb E_{V_0,\varepsilon_Y}\!\left[ \psi(V_0,\varepsilon_Y) \right],\\
q_\tau^*(x) &= m(x) + Q_\tau\!\left( \psi(V_0,\varepsilon_Y) \right), \qquad \tau\in(0,1),
\end{aligned}
\]
where \(\varepsilon_Y\) is an independent random vector sampled from the standard Gaussian. The following theorem establishes residual invariance for these predictors.

\begin{theorem}[Invariance]\label{thm:invariance}
Consider a correctly specified population solution as in Proposition~\ref{prop:popul_sol}. Suppose the DGP assumptions \ref{ass:D1}--\ref{ass:D3} and the method assumptions \ref{ass:M1}--\ref{ass:M2} hold, and the required first moments are finite. Then \(\mu^*\) and, for every \(\tau\in(0,1)\), \(q_\tau^*\) are invariant in the sense of \eqref{eq:invariance_def} over all admissible test distributions \(P\in\mathcal P\).
\end{theorem}

The key mechanism is that the test time predictive construction marginalizes over the latent variation associated with the confounding using a distribution that is unchanged across environments. Consequently, the residuals of the induced mean and quantile functions depend only on noise variables whose joint distribution is unaffected by changes in \(Z\).

\paragraph{Relation to control functions and the role of post-additivity.}
Under Assumption~\ref{ass:M2}, \(\widetilde V\) is a monotone triangular transformation of \(X\) for fixed \(Z\) with \(\widetilde V\ind Z\) and \(\widetilde V\sim\norm(0,I_d)\). For \(d=1\), this forces \(\widetilde V=\Phi^{-1}\bigl(F_{X\mid Z}(X\mid Z)\bigr)\), where \(F_{X\mid Z}\) is the conditional distribution function of \(X \! \mid \! Z\), a Gaussianized version of the control variable of \citet{imbens2009noadditivity}; for \(d>1\), it is its multivariate analogue given by the Knothe--Rosenblatt rearrangement. Since \(\Pi^{Y\mid X=x}\) averages the fitted outcome generator over the marginal distribution of \(\widetilde V\), it is a distributional analogue of the average structural function of \citet{blundell2003endogeneity}.

In contrast to our setting, the control-function literature requires the common-support condition \(\supp(\widetilde V\mid X=x)=\supp(\widetilde V)\) (\citealp{blundell2003endogeneity}; \citealp[Assumption~2]{imbens2009noadditivity}); under this condition and suitable regularity conditions, \(\Pi^{Y\mid X=x}\) coincides with the interventional distribution \(\Pint\). This implies that \(f_0\) is identified up to an additive constant, and it fails in the underidentified settings considered here. For instance, if \(X_1=Z+\eta_1\) and \(X_2=Z+\eta_2\), then \(\eta \! \mid \! X=x\) is supported on the line \(\{\eta_1-\eta_2=x_1-x_2\}\). We do not require \(f_0\) to be identified. Instead, invariance of \(\Pi^{Y\mid X}\) rests on the post-additive restriction of the outcome generator in Assumption~\ref{ass:M1}.

Post-additivity could be replaced by a weaker version of the common-support condition. Let \(W\) denote the part of \(X\) that does not depend on \(Z\) (in the example, \(W=X_1-X_2\)). If \(V_0\) is drawn at test time from the conditional distribution of \(\widetilde V \! \mid \! W=w(x)\), rather than from its marginal distribution, the test-time pairs \((x,V_0)\) stay within the support of the training distribution, and invariance holds without restricting the outcome generator. This requires learning \(W\). With a linear first stage \(X=M_0Z+V\), as in BCF \citep{gnecco2023boosted}, \(W\) is the projection of \(X\) onto the directions not shifted by \(Z\) and can be estimated from \(\widehat M_0\). For a nonlinear first stage \(X=g(Z,\eta)\), \(W\) can be a general nonlinear function of \(X\), which is difficult to learn. We therefore draw \(V_0\) from its marginal distribution and restrict the outcome generator instead. \\

Theorem~\ref{thm:invariance} ensures that the risks of the InvDIV predictors are constant across environments, and Proposition~\ref{prop:predictiveness} shows that masking selects the most predictive among the InvDIV solutions. We next compare InvDIV with the observational conditional distribution \(P_{\mathrm{tr}}^{Y\mid X}\), the target of engression \citep{shen2024engression}, which is optimal in the training environment but may differ from the test conditional distribution \(P^{Y\mid X}\). The following result gives a sufficient condition under which InvDIV attains a lower expected energy score than \(P_{\mathrm{tr}}^{Y\mid X}\) in a test environment in which \(\varepsilon\ind X\).

For distributions \(Q_1,Q_2\) on \(\mathbb R\) with finite first moments, define their energy distance \citep{rizzo2016energy_dist} by
\[
\mathcal{E}(Q_1,Q_2) \coloneqq 2\mathbb E|U-T| - \mathbb E|U-U'| - \mathbb E|T-T'|,
\]
where \(U,U'\sim Q_1\) and \(T,T'\sim Q_2\) are mutually independent.

\begin{proposition}[Comparison with engression]
\label{prop:engression_comparison}
Consider a correctly specified population solution as in
Proposition~\ref{prop:popul_sol}, and suppose the assumptions of
Theorem~\ref{thm:invariance} hold.
Let \(P\in\mathcal P\) satisfy \(\varepsilon\ind X\).
Assume the required first moments exist and all expectations below are finite.
If
\[
\frac12\int \mathcal{E}\!\left( P_{\mathrm{tr}}^{Y\mid X=x}, P^{Y\mid X=x} \right)\,P^X(dx)
>
\mathcal L_{\widetilde f}^{Y\mid X} -\frac12\mathbb E|\varepsilon-\varepsilon'|,
\]
then
\[ -\mathbb E_P\!\left[ S\!\left(\Pi^{Y\mid X},Y\right) \right]
<
-\mathbb E_P\!\left[ S\!\left(P_{\mathrm{tr}}^{Y\mid X},Y\right) \right].
\]
Here, \(\mathcal L_{\widetilde f}^{Y\mid X}\) is the energy loss defined in \eqref{eq:loss_YX}, evaluated at the fitted outcome generator \(\widetilde f\), and \(\varepsilon'\) is an independent copy of \(\varepsilon\).
\end{proposition}

The condition compares two quantities. The left-hand side is the discrepancy between the training and test conditional distributions of \(Y \! \mid \! X\), measured by the energy distance and averaged over the test distribution of \(X\). The right-hand side is the excess energy loss of InvDIV over the optimal test loss \(\frac12\mathbb E|\varepsilon-\varepsilon'|\). If the discrepancy exceeds this excess loss, InvDIV achieves a lower expected test loss than population engression, even though its predictive distribution need not coincide with the true test conditional distribution.

\section{Experiments}\label{sec:experiments}

We evaluate InvDIV's predictive accuracy and stability across environment shifts. In all experiments, \(Z\) influences the covariates \(X\), is observed during training time, and is unavailable at test time. Changes in the distribution of \(Z\) shift the distribution of \(X\) and, in the presence of unobserved confounding, may also change the conditional distribution of \(Y \! \mid \! X\).

Each method is trained once in the reference environment \(e_{\mathrm{tr}}\) and evaluated without retraining across a grid of test environments. For distributional methods, we extract the predictive mean \(\hat\mu(x)\) and quantiles \(\hat q_\tau(x)\), \(\tau\in\{0.1,0.5,0.9\}\), from the fitted predictive distribution. Point-prediction methods are evaluated only for mean prediction. We use
\[
\mathrm{MSE}(e)
=
\mathbb E_e\!\left[(Y-\hat\mu(X))^2\right]
\]
for mean prediction and
\[
\mathrm{Pin}_\tau(e)
=
\mathbb E_e\!\left[\rho_\tau(Y-\hat q_\tau(X))\right],
\qquad
\rho_\tau(u)
=
(\tau-\mathbbm{1}\{u<0\})u,
\]
for quantile prediction. Since both losses depend only on the residual, residual-distribution invariance implies that the corresponding population risk is constant across environments. We therefore assess stability by plotting these risks against \(e\). To capture optimization variability, we repeat training \(10\) times with different random seeds in settings (S1)--(S3), and \(40\) times in the setting (S4). In the figures below, thick lines show the mean over the \(10\) runs and thin lines single runs.

We compare InvDIV\footnote{The
\texttt{R} implementation of InvDIV, together with
the scripts for reproducing the simulations and
real-world data analysis, is available on GitHub
at \url{https://github.com/aholovchak/InvDIV}.} with four baselines. DIV \citep{holovchak2026div} is a generative instrumental variable method that jointly models the distribution of \((X,Y)\mid Z\) and targets the interventional distribution \(\Pint\), but does not explicitly enforce prediction invariance across environment shifts. Engression \citep{shen2024engression} is fitted directly to \(Y \! \mid \! X\) using the energy-score objective and ignores \(Z\). HSIC-X-pen \citep{saengkyongam2022exploiting} is an invariance-based point-prediction method that combines a prediction loss with a penalty encouraging independence between the residuals and \(Z\). Unlike InvDIV and engression, it does not learn a full predictive distribution and therefore does not provide quantile predictions. In the simulations, we also report the causal predictors, given by the mean and quantiles of the true interventional distribution. In the biosignal experiment, we additionally compare with IPP \citep{henzi2025ipp}.

Following Assumption~\ref{ass:M1}, InvDIV uses a post-additive outcome generator \(f_\theta(x,v,e)=m_\theta(x)+\psi_\theta(v,e)\), where \(m_\theta\) and \(\psi_\theta\) are fully connected neural networks. The only exception is (S2), described below. The masking probability is \(\alpha \! = \! 0.01\) in the synthetic experiments and \(\alpha \! = \! 0.05\) in the biosignal experiment. These small values are in line with Proposition~\ref{prop:predictiveness}, where masking acts only as a selection criterion. Appendix~\ref{app:alpha} reports InvDIV in (S1)--(S4) for \(\alpha\in\{0.001,0.01,0.1\}\).

\subsection{Synthetic Data}

We first consider two scenarios, (S1) and (S2), with the same covariate-generating mechanism but different outcome models. We generate \(n_{\mathrm{tr}}=5000\) training observations in the reference environment \(e_{\mathrm{tr}}=1\) and evaluate on test environments
\[
\mathcal E=\{0.25,1,3,5,10,15,20,25\}.
\]
For each environment \(e\in\mathcal E\), we draw
\[
U_1,U_2\stackrel{\mathrm{i.i.d.}}{\sim} \norm(0,1),
\qquad
Z\sim\norm\!\left(0.2(e-1),\frac{1}{e}\right),
\]
and set
\[
X_1=Z+U_1,\qquad X_2=Z+U_2.
\]

\begin{figure}[h!]
        \centering        
        \includegraphics[width=1\textwidth,height=1\textheight,keepaspectratio]{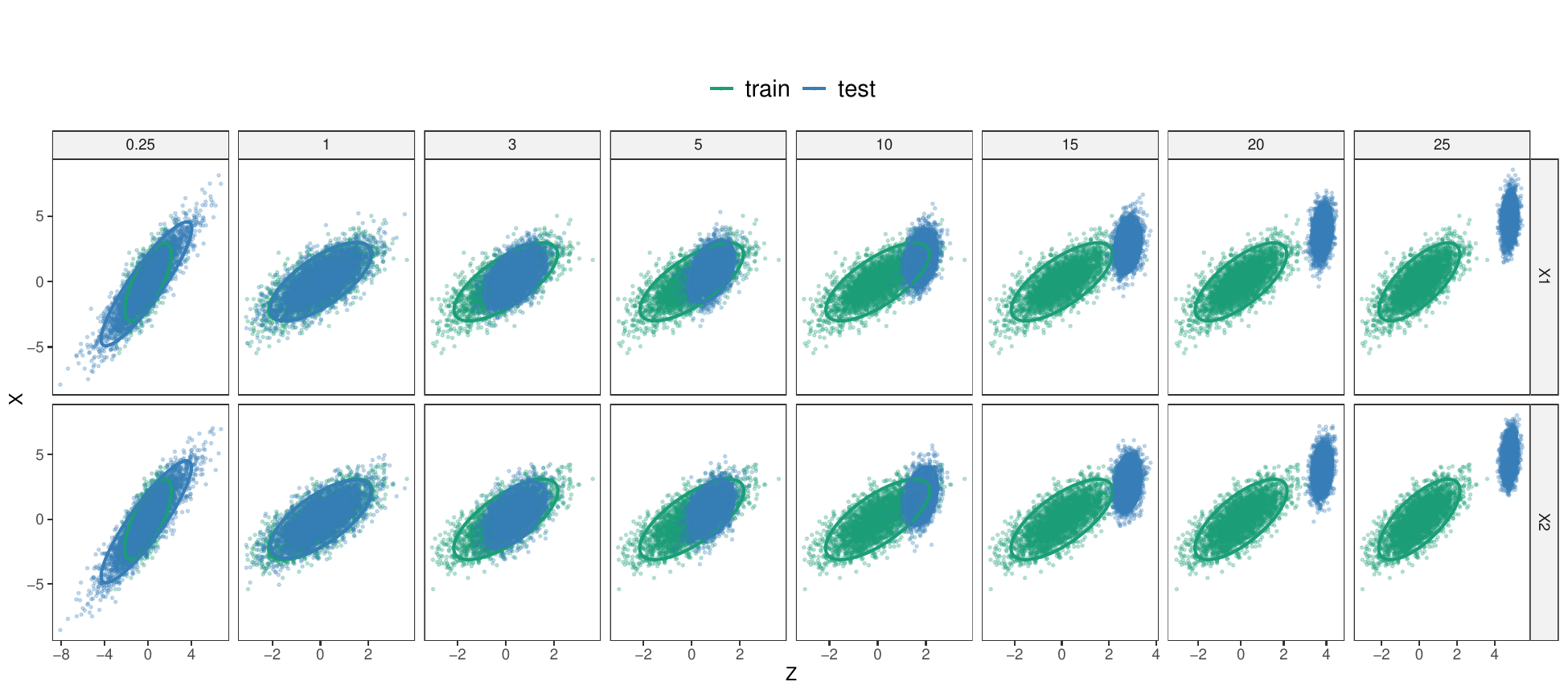}
        \caption{Environment-induced covariate shift in scenarios (S1)--(S2). For each test environment \(e\in\mathcal E\), we show the bivariate marginals \((Z,X_1)\) and \((Z,X_2)\). Green denotes the training environment \(e_{\mathrm{tr}}=1\) and blue the corresponding test environment. Solid contours indicate 95\% covariance ellipses. Larger values of \(e\) correspond to decreasing overlap between the training and test distributions.}
        \label{fig:train_test}
\end{figure}

Thus, changing \(e\) modifies the marginal distribution of \(Z\), and hence that of \(X\), while the latent variables \((U_1,U_2)\) retain the same distribution across environments. Figure~\ref{fig:train_test} illustrates the resulting covariate shift.  Larger values of \(e\) correspond to decreasing overlap between the training and test distributions, making prediction increasingly challenging.

The latent variables \((U_1,U_2)\) affect both \(X\) and \(Y\), inducing unobserved confounding. We consider the following outcome mechanisms.

\begin{figure}[!ht]
    \begin{minipage}{0.48\textwidth}
        \centering \includegraphics[width=1.0\textwidth,height=0.8\textheight,keepaspectratio]{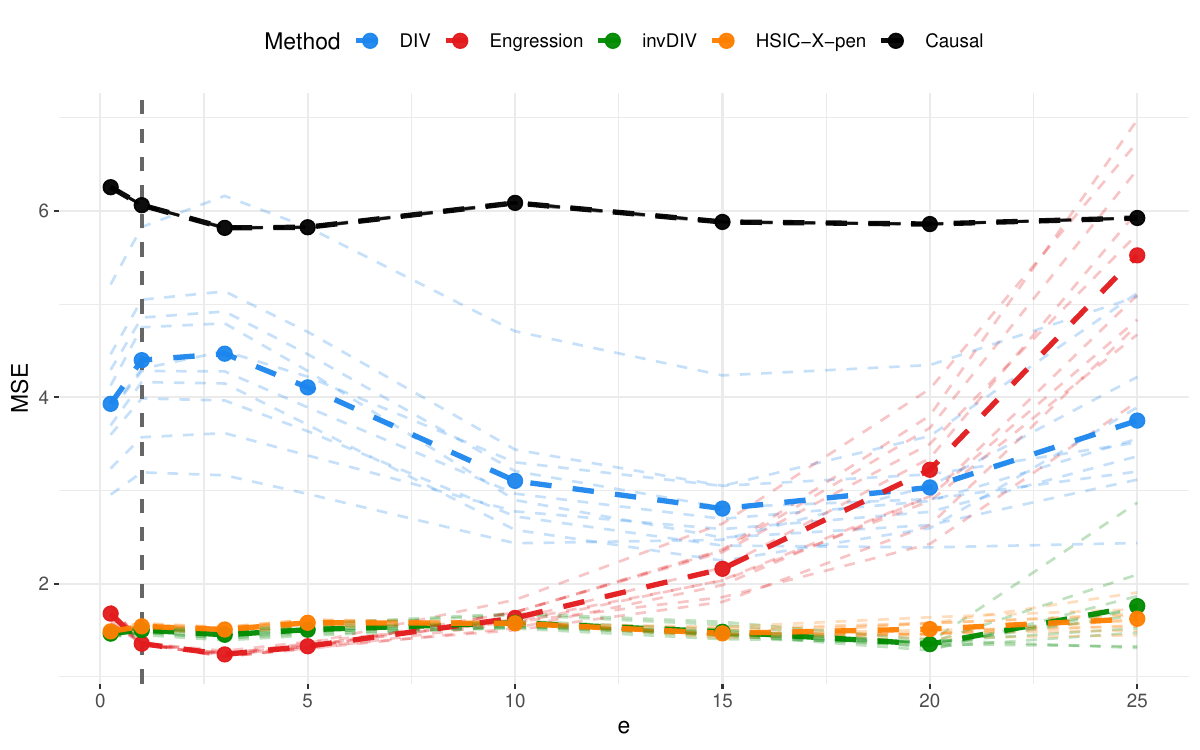}
		\caption{(S1) Mean prediction under the additive-noise outcome. MSE across test environments; the dashed vertical line marks the training environment \(e_{\mathrm{tr}}=1\).}
        \label{fig:s1_mse}
    \end{minipage}
    \hfill
    \begin{minipage}{0.48\textwidth}
        \centering
        \includegraphics[width=1.0\textwidth,height=0.8\textheight,keepaspectratio]{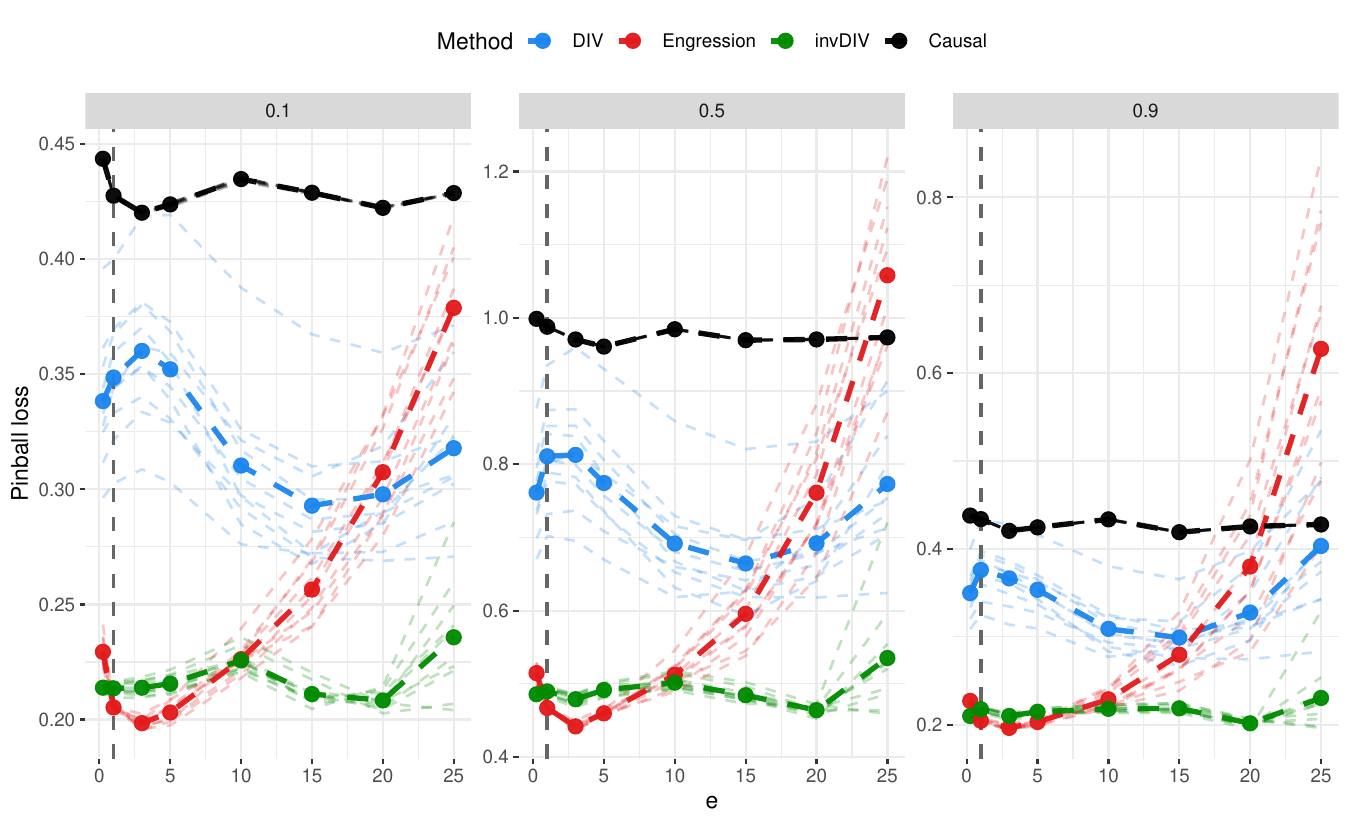}
		\caption{(S1) Quantile prediction under the additive-noise outcome. Pinball loss across test environments; the dashed vertical line marks the training environment \(e_{\mathrm{tr}}=1\).}
        \label{fig:s1_pinball}
    \end{minipage}
\end{figure}

\smallskip
\noindent\textbf{(S1) Additive-noise outcome.}
Let $\varepsilon_Y\sim\norm(0,1)$ be independent of $(Z,U_1,U_2)$ and set
\begin{equation*}\label{eq:sim_s1}
Y \;=\; 4\tanh\!\big(3X_1 + X_2\big)\;+\; \big(U_1 - 2U_2\big)\;+\;\varepsilon_Y.
\end{equation*}
Figures~\ref{fig:s1_mse} and \ref{fig:s1_pinball} show that engression deteriorates as the environment shift becomes stronger, with both MSE and pinball loss increasing markedly for larger values of \(e\). In contrast, InvDIV yields approximately constant risk curves across environments for both mean and quantile prediction, in line with the residual-invariance property established in Theorem~\ref{thm:invariance}. DIV is less stable, with generally higher risks and substantially greater variability across runs. For mean prediction, HSIC-X-pen performs similarly to InvDIV, but as a non-distributional method it does not provide quantile predictions.

\noindent\textbf{(S2) Non-additive outcome.}
Let again \(\varepsilon_Y\sim\norm(0,1)\) be independent of \((Z,U_1,U_2)\), and set
\begin{equation*}\label{eq:sim_s2}
Y =
\mathrm{softplus}\!\Big( \big(3X_1 + X_2\big) + \big(U_1 - 2U_2\big)+\varepsilon_Y \Big).
\end{equation*}
This outcome mechanism is non-additive in the latent noise and therefore falls outside the model class covered by Theorem~\ref{thm:invariance}, and a post-additive outcome generator cannot match \(Y \! \mid \! (X,Z)\). We therefore use an unrestricted outcome generator \(f_\theta(x,v,e)\) here. Since constant MSE and pinball loss across environments are not guaranteed in this setting, we evaluate the methods relative to an \textit{environment-specific oracle}. For each environment \(e\in\mathcal E\), we fit a separate engression model directly to data from that environment and use its fitted conditional distribution as the oracle predictor. Denoting by \(R_e^\ell(\hat f)\) the risk of method \(\hat f\) under loss \(\ell\), we report
\[
\mathrm{Excess}_e^\ell(\hat f)
\coloneqq
R_e^\ell(\hat f)
-
R_e^\ell(\mathrm{oracle}_e),
\]
for squared loss and pinball loss at \(\tau\in\{0.1,0.5,0.9\}\). This measures performance relative to a predictor adapted specifically to each test environment, rather than stability of the absolute risk itself.

\begin{figure}[!ht]
    \begin{minipage}{0.48\textwidth}
        \centering
        \includegraphics[width=1.0\textwidth,height=0.8\textheight,keepaspectratio]{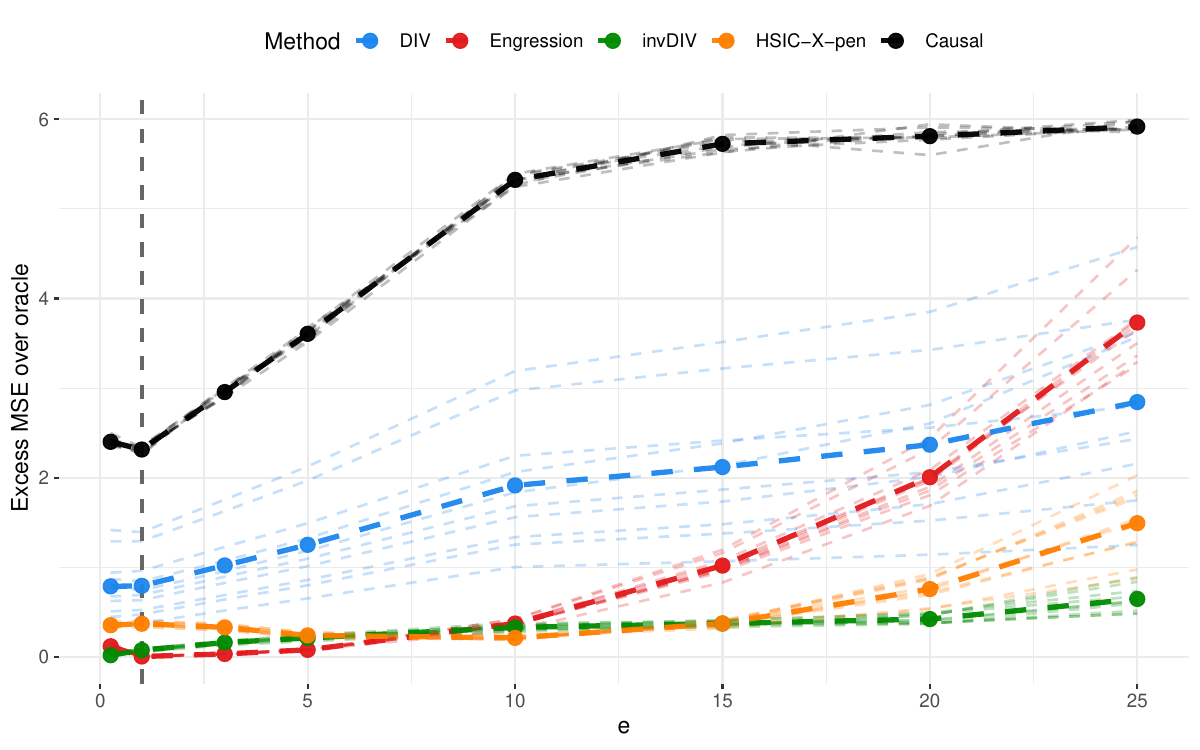}
		\caption{(S2) Excess MSE under the non-additive outcome, relative to an environment-specific oracle fitted directly in each test environment. The dashed vertical line marks \(e_{\mathrm{tr}}=1\).}
        \label{fig:s2_mse}
    \end{minipage}
    \hfill
    \begin{minipage}{0.48\textwidth}
        \centering
        \includegraphics[width=1.0\textwidth,height=0.8\textheight,keepaspectratio]{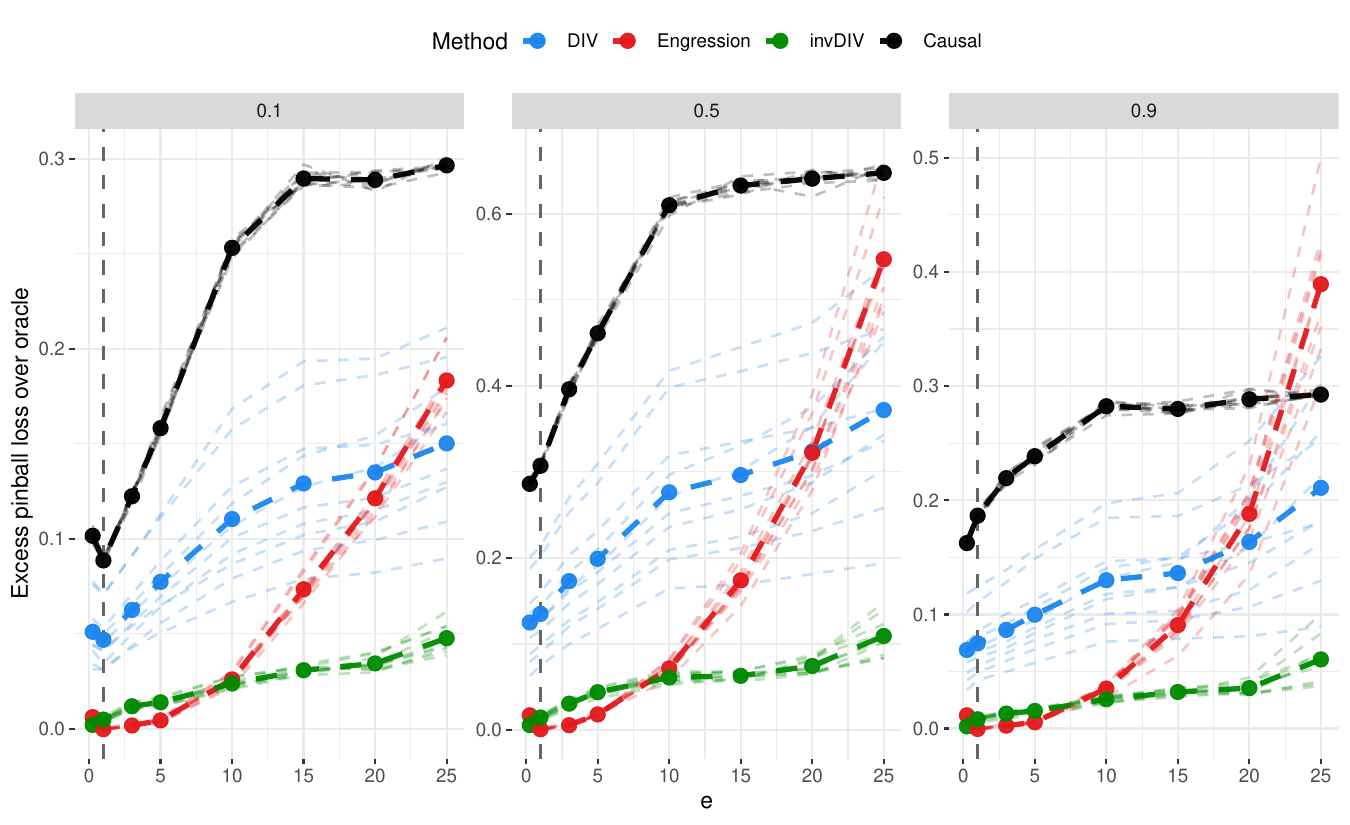}
		\caption{(S2) Excess pinball loss under the non-additive outcome, relative to an environment-specific oracle fitted directly in each test environment. The dashed vertical line marks \(e_{\mathrm{tr}}=1\).}
        \label{fig:s2_pinball}
    \end{minipage}
\end{figure}

Results are shown in Figures~\ref{fig:s2_mse} and \ref{fig:s2_pinball}. Across environments, InvDIV attains low excess risk and shows substantially less variability across runs than DIV, particularly for stronger shifts. This is especially visible for the excess pinball loss in Figure~\ref{fig:s2_pinball}, which remains comparatively low even at large values of \(e\). For excess MSE in Figure~\ref{fig:s2_mse}, HSIC-X-pen performs similarly to InvDIV, but does not provide quantile predictions. Overall, InvDIV remains competitive across the considered shifts despite the non-additive outcome mechanism and the unrestricted outcome generator not being covered by Theorem~\ref{thm:invariance}.

\smallskip
\noindent\textbf{(S3) High-dimensional \(Z\) with a low-dimensional nonlinear representation.} We next consider a setting in which the exogenous variable is high-dimensional, but its effect on the covariates is mediated through a one-dimensional nonlinear representation. Let \(Z\in\mathbb R^q\) with \(q=10\), and generate environments by shifting the mean of \(Z\) along a fixed direction \(v\in\mathbb R^q\),
\[
Z \sim \norm\!\bigl(0.25(e-1)\,v,\;I_q\bigr),
\qquad \|v\|=1.
\]
The covariates depend on \(Z\) only through the scalar representation
\[
r(Z) = 0.8\, w^\top \tanh(W Z+b) + 0.6\, v^\top Z,
\]
where \(W\in\mathbb R^{4\times q}\), \(b,w\in\mathbb R^4\) are fixed across environments. We set
\[
X_1=r(Z)+U_1, \qquad X_2=r(Z)+U_2,
\]
with \(U_1,U_2\stackrel{\mathrm{i.i.d.}}{\sim}\norm(0,1)\), and use the outcome mechanism of (S1),
\[
Y = 4\tanh\big(3X_1+X_2\big) + \big(U_1-2U_2\big) + \varepsilon_Y,
\qquad \varepsilon_Y\sim\norm(0,1).
\]
This design keeps the confounding structure of (S1), but replaces the scalar exogenous variable by \(Z\in\mathbb R^{10}\), whose information relevant for \(X\) is contained in the scalar summary \(r(Z)\). For InvDIV, we use MLP encoders for \(Z\) in \(g\) and \(h\), and for DIV the same encoder in its generator (see Section~\ref{subsec:encoder}). Each encoder maps \(Z\) to a two-dimensional embedding, so its dimension is not matched to that of \(r(Z)\).

\begin{figure}[!ht]
    \begin{minipage}{0.48\textwidth}
        \centering
        \includegraphics[width=1.0\textwidth,height=0.8\textheight,keepaspectratio]{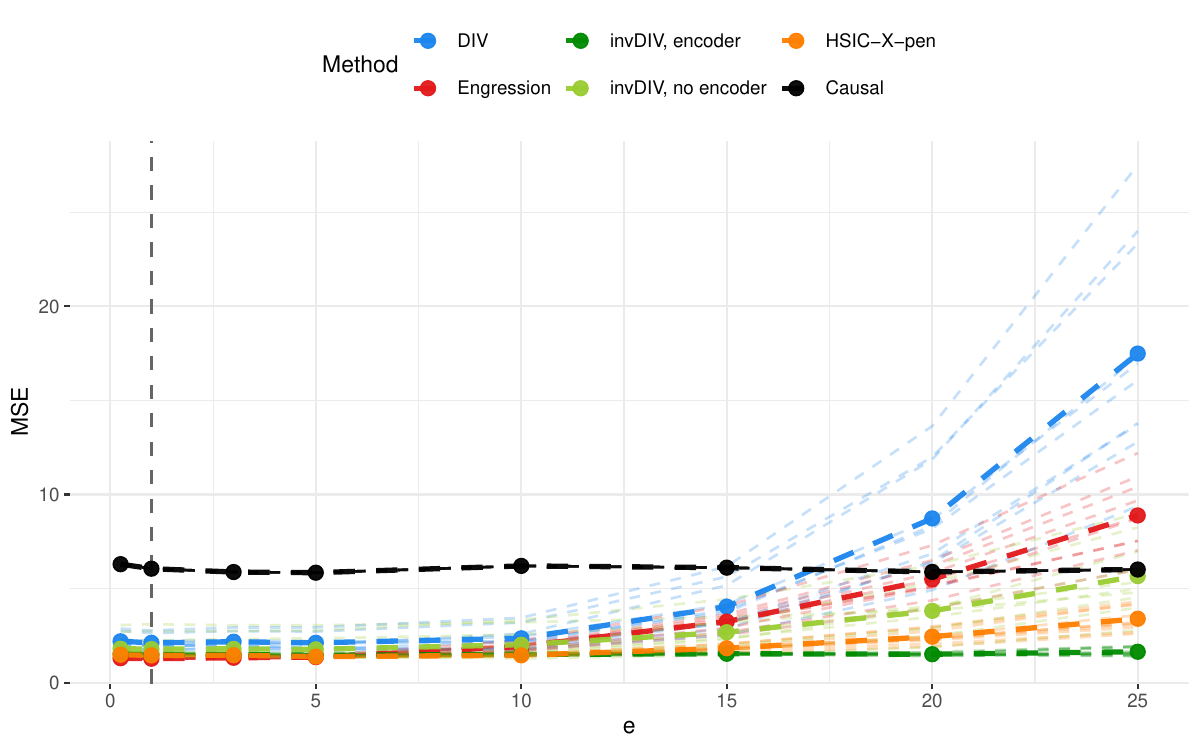}
		\caption{(S3) Mean prediction with high-dimensional \(Z\). MSE across test environments for \(Z\in\mathbb R^{10}\), where \(Z\) affects \(X\) through the scalar nonlinear representation \(r(Z)\). Both InvDIV and DIV use low-dimensional MLP encoders for \(Z\). The dashed vertical line marks \(e_{\mathrm{tr}}=1\).}
        \label{fig:mlpq10_mse}
    \end{minipage}
    \hfill
    \begin{minipage}{0.48\textwidth}
        \centering
        \includegraphics[width=1.0\textwidth,height=0.8\textheight,keepaspectratio]{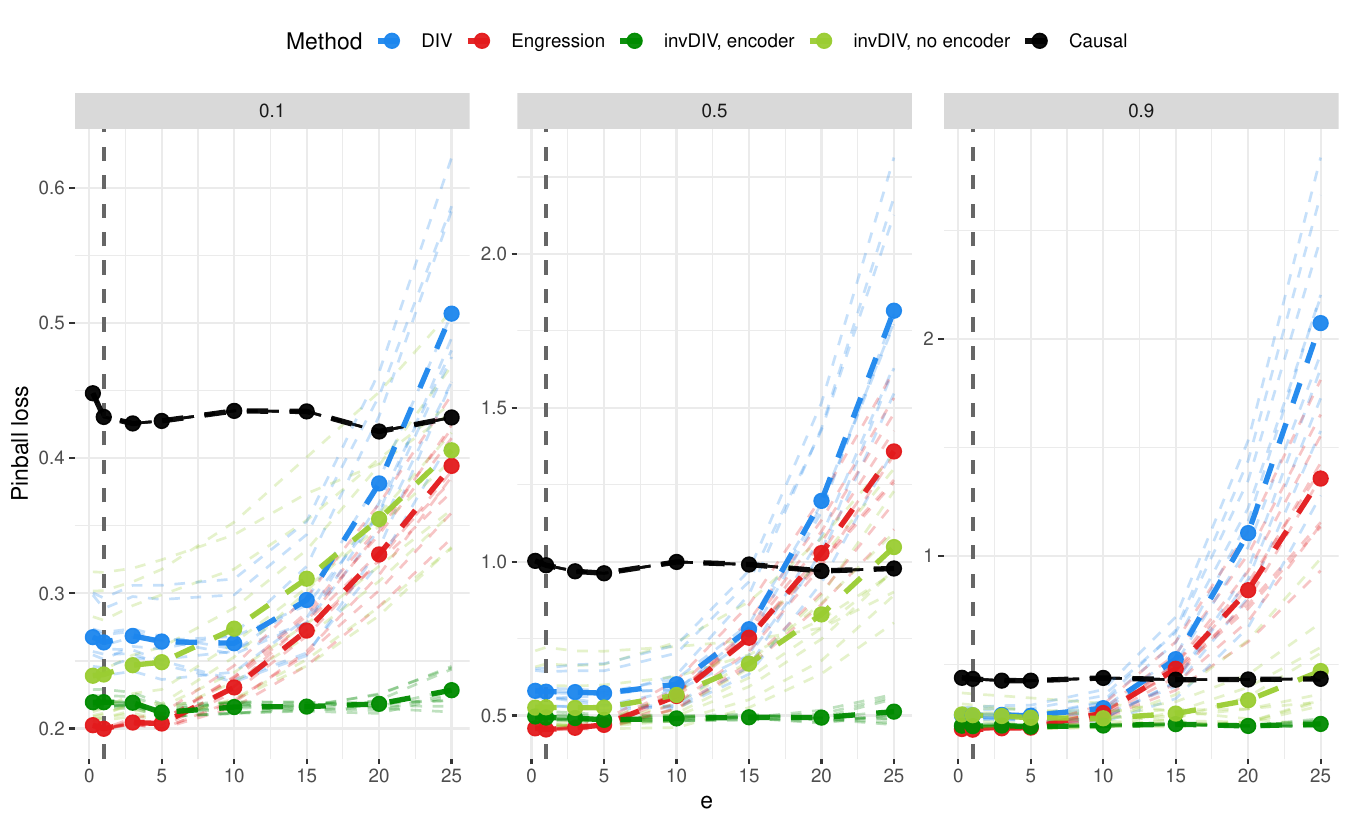}
		\caption{(S3) Quantile prediction with high-dimensional \(Z\). Pinball loss across test environments for \(Z\in\mathbb R^{10}\), where \(Z\) affects \(X\) through the scalar nonlinear representation \(r(Z)\). Both InvDIV and DIV use low-dimensional MLP encoders for \(Z\). The dashed vertical line marks \(e_{\mathrm{tr}}=1\).}
        \label{fig:mlpq10_pinball}
    \end{minipage}
\end{figure}

Results are shown in Figures~\ref{fig:mlpq10_mse} and \ref{fig:mlpq10_pinball}. For shifts up to \(e=10\), all methods except the causal predictor have similar risk. For \(e\ge 15\), a large part of the test covariates lies outside the range seen in training, where none of the methods is constrained by the data. In this range, the risks of DIV, engression and HSIC-X-pen increase, while the risk of InvDIV with the encoder stays nearly constant.

The encoder is important for InvDIV in this setting: without it, the risk of InvDIV increases under strong shifts. Both steps of InvDIV depend on \(Z\), since the generator \(g\) models \(X\mid Z\) and the map \(h(X,Z)\) recovers the hidden variable used to model \(Y\mid X,Z\), and both are easier to learn from a low-dimensional representation of \(Z\) than from the raw \(Z\in\mathbb R^{10}\).

\smallskip

\noindent\textbf{(S4) Estimation of causal function.} Finally, we evaluate InvDIV
in the nonlinear IV benchmark of \citet{singh2019kiv} to assess its ability to
recover causal-function targets. Let
\(W, H, \varepsilon \overset{\text{i.i.d.}}{\sim} \norm\) and
\begin{align*}
Z &= \Phi(W), \qquad
X = \Phi\big((W+H)/\sqrt2\big), \qquad
Y = f(X) + \varepsilon_Y, \\
f(x) &= \log\big(|16x-8|+1\big)\,\mathrm{sgn}(x-0.5), \qquad
\varepsilon_Y = \tfrac12 H + \sqrt{3/4}\,\varepsilon,
\end{align*}
where \(\Phi\) is the standard normal distribution function. The hidden variable
\(H\) affects both \(X\) and \(Y\), so \((X,Y)\) is confounded, while \(Z\) affects
\(Y\) only through \(X\) and \(\mathbb E[\varepsilon_Y \mid Z] = 0\). Under
\(\mathrm{do}(X=x)\), \(Y = f(x) + \varepsilon_Y\) with
\(\varepsilon_Y \sim \norm\), so the interventional mean is \(f(x)\) and
the interventional \(\tau\)-quantile is \(f(x) + \Phi^{-1}(\tau)\). Following
\citet{singh2019kiv} and \citet{christiansen2022}, we evaluate recovery of these
targets on the support of \(X\). For each training sample size
\(n_{\mathrm{train}} \in \{1000, 5000, 10000\}\), we draw one training set and fit
each method \(40\) times with different random initialisations. For the
interventional mean, we compute the mean squared error between \(f\) and the
predictive mean of the fitted model over \(1000\) equally spaced points
\(x_j \in [0,1]\). For the interventional quantiles,
\(\tau \in \{0.1, 0.5, 0.9\}\), we compute the mean squared error between the true
and the predicted quantiles on the same grid.

\begin{figure}[!ht]
    \begin{minipage}{0.48\textwidth}
        \centering
        \includegraphics[width=1.0\textwidth,height=0.8\textheight,keepaspectratio]{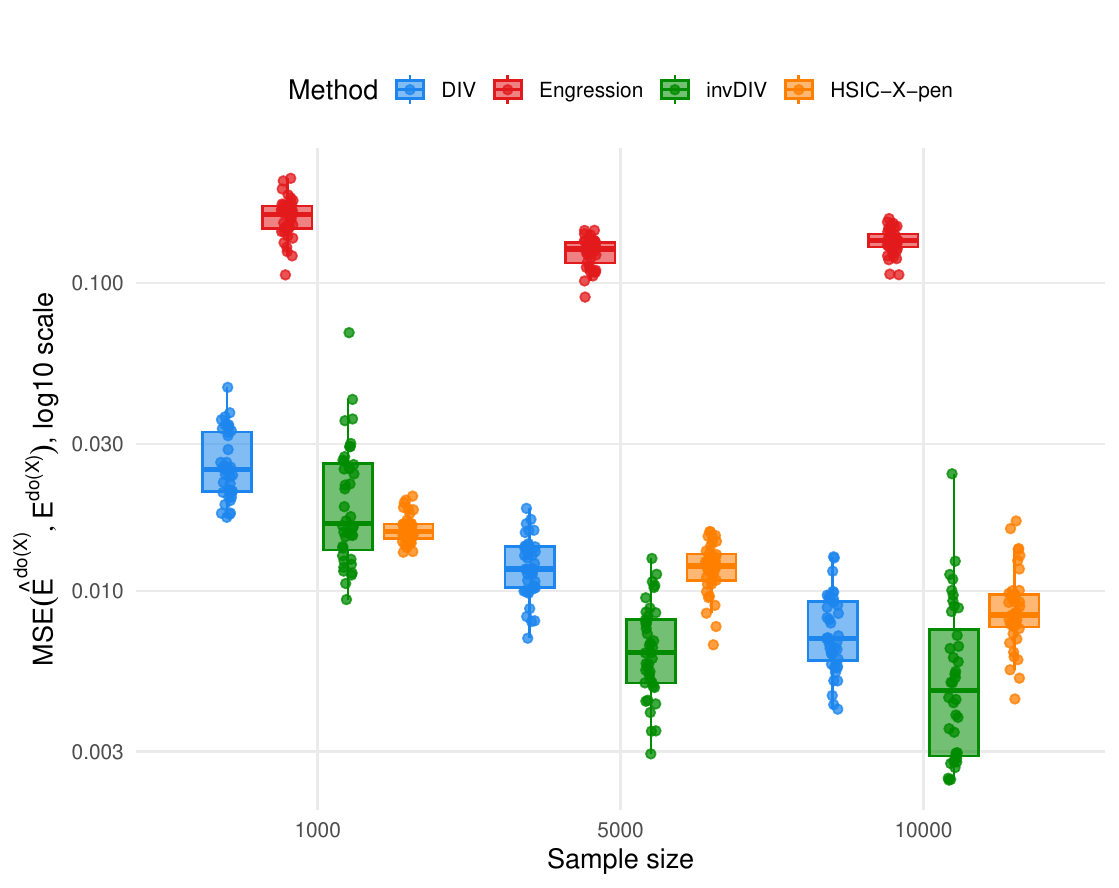}
		\caption{(S4) Estimation of the interventional mean function. Estimation error across training sample sizes, evaluated on the support of \(X\), without distribution shift.}
        \label{fig:s4_mean}
    \end{minipage}
    \hfill
    \begin{minipage}{0.48\textwidth}
        \centering
        \includegraphics[width=1.0\textwidth,height=0.8\textheight,keepaspectratio]{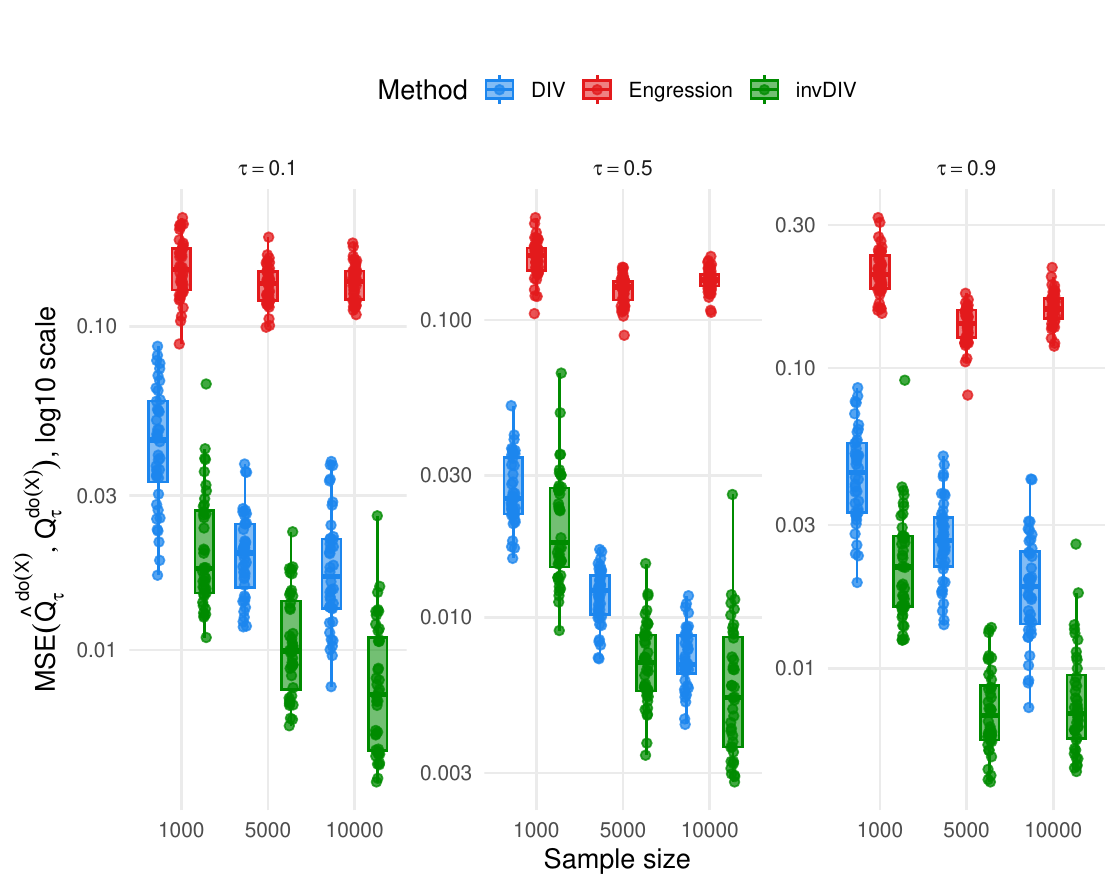}
		\caption{(S4) Estimation of the interventional quantile functions (\(\tau\in\{0.1,0.5,0.9\}\)). Estimation error across training sample sizes, evaluated on the support of \(X\), without distribution shift.}
        \label{fig:s4_quantile}
    \end{minipage}
\end{figure}

For the interventional mean function benchmark (Figure~\ref{fig:s4_mean}), InvDIV achieves a lower estimation error than DIV at all considered sample sizes, and the lowest error among all methods for $n_{\text{train}} \in \{5000, 10000\}$. At the smallest sample size, HSIC-X-pen \citep{saengkyongam2022exploiting} performs comparably to InvDIV, with a smaller spread across runs. For the interventional quantile function benchmark (Figure~\ref{fig:s4_quantile}), InvDIV outperforms DIV across all considered quantiles and all sample sizes, showing that its gains are not limited to the interventional mean but extend to the distributional target.

\subsection{Biosignal Data}

We evaluate the methods on a real-world physiological prediction task based on the VitalDB data set \citep{lee2022vitaldb}. The input \(X\) consists of raw photoplethysmography (PPG) waveforms sampled at \(125\,\mathrm{Hz}\), split into \(10\)-second segments with \(1250\) time points per segment. The outcome \(Y\) is cardiac output (CO), averaged over the same segment. Each subject defines an environment, and the goal is to predict CO from raw PPG while generalizing to unseen subjects. We do not require the held-out test environments to satisfy the domination assumption~\ref{ass:D3}. Thus, this experiment also evaluates the empirical generalization of InvDIV beyond the setting covered by our theoretical guarantees.

We use \(10\)-fold subject-wise cross-validation, holding out entire subjects for evaluation. To handle the temporally structured raw PPG signal, we train a 1-D convolutional neural network (CNN) within each training fold to predict CO from the raw segment using an L2 loss, and use its penultimate-layer representation as \(U=E_\omega(X)\). The distributional models are then trained in this learned feature space, while the subject identifier \(Z\) is represented by a learned lookup embedding. We compare InvDIV with DIV, engression and IPP \citep{henzi2025ipp}, using the same CNN representation and comparable neural backbones. IPP requires discrete training environments and is therefore used only in this experiment, with subjects as environments. It fits a conditional generator of the same form as engression and penalizes the variance of the subject-level energy scores across training subjects. The penalty weight is chosen by leave-subjects-out validation within each training fold. All methods return predictive samples, from which we compute the predictive mean and empirical predictive quantiles at \(\tau\in\{0.1,0.5,0.9\}\). We use \(\alpha=0.05\) here, since consecutive segments of a subject are strongly dependent, so the effective sample size is much smaller than the number of segments, and a larger \(\alpha\) keeps the number of effectively distinct masked observations sufficiently large.

Predictive accuracy is evaluated at the subject level. For point prediction, we compute the normalized mean squared error
\[
\mathrm{nMSE}_j
\coloneqq
\frac{
\frac{1}{T_j}\sum_{t=1}^{T_j}
\left(y_{j,t}-\widehat y_{j,t}\right)^2
}{
\operatorname{Var}\!\left(\{y_{j,t}\}_{t=1}^{T_j}\right)
},
\]
where \(j\) indexes the held-out subject and \(T_j\) is the number of test segments for subject \(j\). The normalization makes errors comparable across subjects with different levels of CO variability. For quantile prediction, we report the normalized subject-level pinball loss
\[
\mathrm{nPin}_{\tau,j}
\coloneqq
\frac{
\frac{1}{T_j}\sum_{t=1}^{T_j}
\ell_\tau\!\left(y_{j,t},\widehat q_{\tau,j,t}\right)
}{
\operatorname{sd}\!\left(\{y_{j,t}\}_{t=1}^{T_j}\right)
},
\qquad
\tau\in\{0.1,0.5,0.9\}.
\]

To assess robustness under subject-induced distribution shift, we summarize the empirical distribution of subject-level losses using \textit{conditional value at risk} (CVaR) curves, following their recent use for robustness analysis in physiological prediction~\citep{saengkyongam2026anticausal}. For a subject-level loss \(L\), either \(\mathrm{nMSE}\) or \(\mathrm{nPin}_{\tau}\), and a level \(\beta\in(0,1)\), we define
\[
\mathrm{CVaR}_{\beta}(L)
\coloneqq
\mathbb{E}\left[ L \,\middle|\, L \ge Q_{\beta}(L) \right],
\]
where \(Q_{\beta}(L)\) denotes the empirical \(\beta\)-quantile of the subject-level loss distribution. Increasing \(\beta\) shifts the focus from overall subject-level performance toward increasingly severe worst-subject behavior, indicating whether poor performance is widespread or concentrated among a small number of difficult environments.

\begin{figure}[!ht]
    \begin{minipage}{0.48\textwidth}
        \centering
        \includegraphics[width=\textwidth]{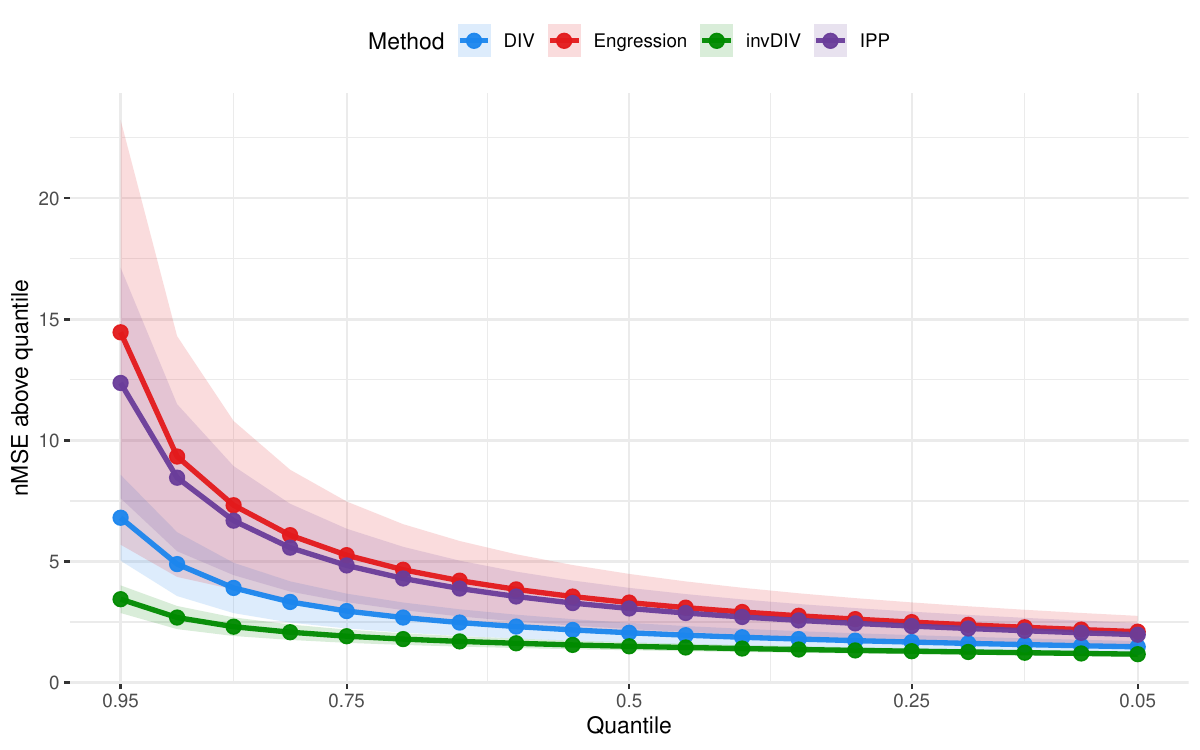}
    \caption{CVaR curves of subject-level nMSE on VitalDB PPG--CO task. Higher \(\beta\) focuses on increasingly difficult held-out subjects; lower curves indicate better robust prediction performance. Shaded bands show pointwise \(\pm 1.96\) SE bands for tail mean.}
    \label{fig:cvar_nmse}
    \end{minipage}
    \hfill
    \begin{minipage}{0.48\textwidth}
        \centering
        \includegraphics[width=\textwidth]{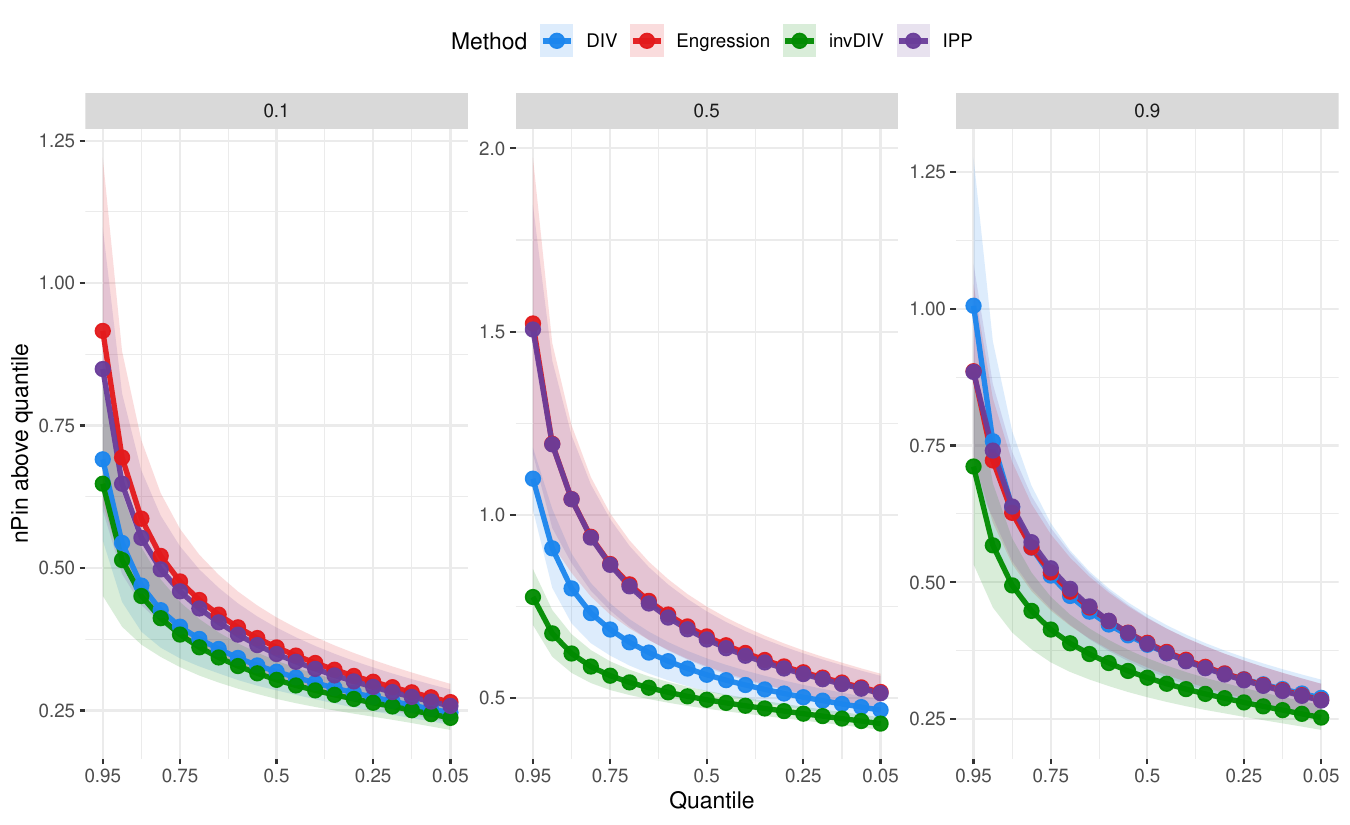}
    \caption{CVaR curves of normalized pinball loss (nPin). Panels correspond to predictive quantile levels \(\tau\in\{0.1,0.5,0.9\}\); lower curves indicate better robust distributional prediction. Shaded bands show pointwise \(\pm 1.96\) SE bands for tail mean.}
    \label{fig:cvar_npinball}
    \end{minipage}
\end{figure}

Results are shown in Figures~\ref{fig:cvar_nmse} and \ref{fig:cvar_npinball}. For subject-level nMSE, InvDIV has the lowest CVaR curve across the full range of quantile levels, indicating better overall performance as well as improved robustness for the worst-performing subjects. DIV improves over engression and IPP, but remains above InvDIV, particularly in the upper tail. IPP improves only slightly over engression. For normalized pinball loss, InvDIV again has the lowest CVaR curve at all three quantile levels. For \(\tau\in\{0.1,0.5\}\), the baselines are ordered as for nMSE, while for \(\tau=0.9\) they perform similarly except in the upper tail, where DIV is worst.

\section{Conclusion and Future Work}

We studied prediction under environment shifts induced by an observed training-only variable \(Z\) in the presence of latent dependence between covariate and outcome noise. In this setting, changes in the marginal distribution of \(Z\) propagate through the covariates and can alter the conditional distribution \(Y \! \mid \! X\), so predictors optimized for the training distribution need not generalize across environments. To address this, we proposed InvDIV, a two-step generative procedure that learns a test time predictive distribution while using \(Z\) only during training.

Our approach combines distributional regression with an invariance constraint. At the population level, under the structural and support conditions considered in this work, we characterize the learned latent representation and the resulting test time predictive distribution, and show that the induced mean and quantile predictors satisfy residual-distribution invariance across admissible environment shifts. The masking regularisation further provides a mechanism for favoring more predictive solutions while retaining the invariance structure of InvDIV.

Empirically, InvDIV performs well across a range of synthetic and real-world settings. In the additive setting covered by our theory, it yields approximately stable mean and quantile risks across environment shifts. The experiments also suggest that the method can remain effective under non-additive outcome mechanisms beyond the current theoretical guarantees. In the high-dimensional environment setting, learning a low-dimensional representation of \(Z\) improves the stability of InvDIV under stronger shifts. In the nonlinear IV benchmark, InvDIV shows finite-sample improvements over DIV for both interventional mean and distributional estimation, while in the VitalDB application it provides improved robustness across unseen subjects for both mean and quantile prediction.

Our work opens several directions for future research. First, although the InvDIV methodology is not restricted to additive outcome models, the present invariance theory relies on this assumption, and extending it to more general non-additive outcome mechanisms is a natural next step. Second, our current theoretical guarantees require the test distribution of \((X,Z)\) to be dominated by the corresponding training distribution. Extending these guarantees to previously unseen environments would require additional assumptions that allow for extrapolation beyond the training distribution. A third possible direction is the domain adaptation setting, in which unlabelled covariates from the test distribution are available. 
Here, one could use this additional information to learn a generative model that makes predictions targeted to the specific test distribution.

More broadly, our results suggest that combining flexible generative models with invariance principles is a promising route to prediction under distribution shifts. We hope that InvDIV is a useful step toward distributional predictive methods that remain reliable under latent confounding and shifts in the instrument distribution.

\clearpage

\bibliography{biblio}
\bibliographystyle{abbrvnat}

\clearpage
\appendix

The appendix provides proofs of the theoretical results presented in the main text and additional experimental results. Appendix~\ref{app:InvDIV_proofs} establishes the population characterization of the two-step InvDIV objective and proves the predictive-selection result for stochastic masking. Appendix~\ref{app:theory_proofs} then establishes the representation result for the learned latent variable, proves residual distribution invariance of the induced mean and quantile predictors, and provides the proof of the comparison with population engression. Finally, Appendix~\ref{app:alpha} studies the sensitivity of InvDIV to the masking probability \(\alpha\) in the synthetic settings (S1)--(S4).

\section{Proofs of Section~\ref{sec:InvDIV_method}} \label{app:InvDIV_proofs}

\subsection{Proofs of Section~\ref{subsec:invdiv}}

This section justifies the population interpretation of the two-step InvDIV objective. The key point is that each term in the objective is a (conditional) energy-score loss and is therefore minimized, at the population level, by the corresponding true conditional distribution. The proof of Proposition~\ref{prop:popul_sol} applies strict properness to the conditional distribution of \(X \! \mid \! Z\), the Gaussian reference distribution for \(V^{\widetilde g} \! \mid \! Z\), and the conditional distribution of \(Y \! \mid \! (X,Z)\).

\begin{proof}[Proof of Proposition~\ref{prop:popul_sol}]
Throughout the proof, we work under the training distribution
\(P_{\mathrm{tr}}\). We use strict properness of the energy score over distributions with finite first moment. Thus, if \(P\neq Q\), then
\[ -\mathbb E_{Y\sim Q}[S(Q,Y)] < -\mathbb E_{Y\sim Q}[S(P,Y)].
\]

Let \(\varepsilon_X,\varepsilon_X',\varepsilon_Y,\varepsilon_Y'\) be mutually independent standard Gaussian random vectors of the appropriate dimensions, independent of \((X,Y,Z)\). Correct specification means that there exists a triple \((g^\star,f^\star,h^\star)\) such that
\begin{align*}
\bigl(g^\star(Z,\varepsilon_X)\mid Z=z\bigr) &\eqdist
(X\mid Z=z), &&\text{for }P_{\mathrm{tr}}^Z\text{-a.e. }z,\\
\bigl(f^\star(X,h^\star(X,Z),\varepsilon_Y) \mid X=x,Z=z\bigr) &\eqdist 
(Y\mid X=x,Z=z), &&\text{for }P_{\mathrm{tr}}^{(X,Z)}\text{-a.e. }(x,z),\\
\bigl(h^\star(g^\star(Z,\varepsilon_X),Z)\mid Z=z\bigr) &\eqdist 
\norm(0,I_d), &&\text{for }P_{\mathrm{tr}}^Z\text{-a.e. }z.
\end{align*}

\textit{Step 1 (matching \(P^{X\mid Z}\)).}
Let \(g^\diamond\in\mathcal G\) be any candidate and let
\(P_{g^\diamond}^{X\mid Z=z}\) denote the conditional distribution induced
by \(g^\diamond(z,\varepsilon_X)\). Let \(\mathcal Z_X\) be the set where the conditional distributions differ:
$$
\mathcal Z_X\coloneqq
\left\{z:P_{g^\diamond}^{X\mid Z=z}\neq P_{\mathrm{tr}}^{X\mid Z=z}\right\}.
$$

Suppose that \(P_{\mathrm{tr}}^Z(\mathcal Z_X)>0\). By strict properness, for \(P_{\mathrm{tr}}^Z\)-a.e. \(z\in\mathcal Z_X\),
\[ -\mathbb E_{X\sim P_{\mathrm{tr}}^{X\mid Z=z}} \left[ S\!\left(P_{\mathrm{tr}}^{X\mid Z=z},X\right) \right]
<
-\mathbb E_{X\sim P_{\mathrm{tr}}^{X\mid Z=z}} \left[ S\!\left(P_{g^\diamond}^{X\mid Z=z},X\right) \right].
\]
Integrating over \(Z\) gives a strict increase in the first-step population objective \eqref{eq:twostep_div1}. Therefore, \(g^\diamond\) cannot be a population minimizer. Hence every first-step population minimizer \(\widetilde g\) satisfies
\[
\bigl(\widetilde g(Z,\varepsilon_X)\mid Z=z\bigr)
\eqdist (X\mid Z=z) \qquad \text{for }P_{\mathrm{tr}}^Z\text{-a.e. }z.
\]

\textit{Step 2 (matching \(P^{Y\mid X,Z}\) and ensuring \(V \ind Z\)).}
Fix a first-step population minimizer \(\widetilde g\). By Step 1,
\[
\bigl(\widetilde g(Z,\varepsilon_X)\mid Z=z\bigr) \eqdist
(X\mid Z=z) \qquad \text{for }P_{\mathrm{tr}}^Z\text{-a.e. }z.
\]
Since \(g^\star\) satisfies the same conditional matching property,
\[
\begin{aligned}
\bigl( h^\star(\widetilde g(Z,\varepsilon_X),Z) \mid Z=z \bigr)
&\eqdist \bigl( h^\star(g^\star(Z,\varepsilon_X),Z) \mid Z=z \bigr)\\
&\eqdist \norm(0,I_d)
\end{aligned}
\]
for \(P_{\mathrm{tr}}^Z\)-a.e. \(z\). Moreover,
\((f^\star,h^\star)\) attains the correct conditional outcome distribution.
Thus, under correct specification, the lower bounds of the two terms in the second-step objective can be attained simultaneously. Consequently, every second-step population minimizer must minimize both terms.

\textit{Step 2a (ensuring \(V\ind Z\)).}

Let \(h^\diamond\in\mathcal H\) be any candidate
and define
\[
V^{\widetilde g}_\diamond \coloneqq h^\diamond(\widetilde g(Z,\varepsilon_X),Z).
\]
Let
\[ \mathcal Z_V \coloneqq
\left\{ z: P^{V^{\widetilde g}_\diamond\mid Z=z} \neq \norm(0,I_d) \right\}.
\]
If \(P_{\mathrm{tr}}^Z(\mathcal Z_V)>0\), strict properness of the energy score implies that the \(V\)-term in \eqref{eq:twostep_div2} is strictly larger than its minimum. Since the two lower bounds can be attained simultaneously, no population minimizer can satisfy
\(P_{\mathrm{tr}}^Z(\mathcal Z_V)>0\). Therefore,
\[
\bigl( \widetilde h( \widetilde g(Z,\varepsilon_X),Z ) \mid Z=z \bigr)
\eqdist \norm(0,I_d) \qquad \text{for }P_{\mathrm{tr}}^Z\text{-a.e. }z.
\]

By Step 1,
\[
\bigl(\widetilde g(Z,\varepsilon_X)\mid Z=z\bigr) \eqdist (X\mid Z=z)
\qquad \text{for }P_{\mathrm{tr}}^Z\text{-a.e. }z.
\]
Applying the measurable map \(x\mapsto\widetilde h(x,z)\) to the conditional equality in Step 1 and using the preceding result gives

$$
\bigl(\widetilde h(X,Z)\mid Z=z\bigr)
\eqdist \norm(0,I_d)
\qquad\text{for }P_{\mathrm{tr}}^Z\text{-a.e. }z.
$$

Hence \(\widetilde V\coloneqq\widetilde h(X,Z)\) satisfies
\(\widetilde V\sim\norm(0,I_d)\) and \(\widetilde V\ind Z\).

\textit{Step 2b (matching \(P^{Y\mid X,Z}\)).}
For any candidate pair \((f^\diamond,h^\diamond)\), let
\(P_{f^\diamond,h^\diamond}^{Y\mid X=x,Z=z}\) denote the conditional
distribution induced by
\[
f^\diamond(x,h^\diamond(x,z),\varepsilon_Y).
\]
Define
\[
\mathcal A \coloneqq
\left\{ (x,z): P_{f^\diamond,h^\diamond}^{Y\mid X=x,Z=z} \neq P_{\mathrm{tr}}^{Y\mid X=x,Z=z} \right\}.
\]
Suppose that \(P_{\mathrm{tr}}^{(X,Z)}(\mathcal A)>0\). By strict
properness, for \(P_{\mathrm{tr}}^{(X,Z)}\)-almost every \((x,z)\in\mathcal A\),
\[
-\mathbb E_{Y\sim P_{\mathrm{tr}}^{Y\mid X=x,Z=z}}
\left[ S\!\left(P_{\mathrm{tr}}^{Y\mid X=x,Z=z},Y\right) \right]
<
-\mathbb E_{Y\sim P_{\mathrm{tr}}^{Y\mid X=x,Z=z}}
\left[ S\!\left( P_{f^\diamond,h^\diamond}^{Y\mid X=x,Z=z},Y \right) \right].
\]
Integrating over \((X,Z)\) gives a strict increase in the ``\(Y\)-term'' of the second-step population objective. Since both second-step lower bounds are simultaneously attainable, such a pair cannot be a population minimizer. Therefore, every second-step population minimizer \((\widetilde f,\widetilde h)\) satisfies
\[
\bigl( \widetilde f( X,\widetilde h(X,Z),\varepsilon_Y ) \mid X=x,Z=z \bigr)
\eqdist (Y\mid X=x,Z=z)
\]
for \(P_{\mathrm{tr}}^{(X,Z)}\)-a.e. \((x,z)\).

Combining Step 1 and Steps 2a--2b proves the proposition.
\end{proof}

\subsection{Proofs of Section~\ref{subsec:most_pred}}

We next justify the predictive-selection claim. Lemma~\ref{lemma:masking} shows that, at the population level, replacing \(V\) with an independent reference draw with probability \(\alpha\) interpolates the outcome loss between the \(Y \! \mid \! (X,Z)\) and \(Y\mid X\) energy losses. Proposition~\ref{prop:predictiveness} then shows that, as \(\alpha\downarrow0\), masking selects solutions with the smallest \(Y\mid X\) energy loss among those that minimize the unmasked InvDIV objective.

\begin{proof}[Proof of Lemma~\ref{lemma:masking}]
Conditioning on \(B\) gives
\begin{align*}
\mathcal L_f^{\alpha\text{-mask}}
&=
\alpha\,
\mathbb E\!\left[
\left.
\left\|
Y-f(X,V_\alpha^{\mathrm m},\varepsilon_Y)
\right\|
-
\frac12
\left\|
f(X,V_\alpha^{\mathrm m},\varepsilon_Y) - f(X,V_\alpha^{\mathrm m\prime},\varepsilon_Y')
\right\|
\,\right|\,B=1
\right]
\\
&\quad+
(1-\alpha)\,
\mathbb E\!\left[
\left.
\left\|
Y-f(X,V_\alpha^{\mathrm m},\varepsilon_Y)
\right\|
-
\frac12
\left\|
f(X,V_\alpha^{\mathrm m},\varepsilon_Y)
-
f(X,V_\alpha^{\mathrm m\prime},\varepsilon_Y')
\right\|
\,\right|\,B=0
\right].
\end{align*}

If \(B=1\), then
\[
V_\alpha^{\mathrm m}=V_0, \qquad V_\alpha^{\mathrm m\prime}=V_0',
\]
whereas if \(B=0\), then
\[
V_\alpha^{\mathrm m} = V_\alpha^{\mathrm m\prime} = V.
\]
Since \(B\) is independent of all random variables entering the two losses, the conditional expectations therefore reduce to
\begin{align*}
\mathcal L_f^{\alpha\text{-mask}}
&=
\alpha\,
\mathbb E\bigg[
\left\| Y-f(X,V_0,\varepsilon_Y) \right\|
- \frac12 \left\| f(X,V_0,\varepsilon_Y) - f(X,V_0',\varepsilon_Y') \right\|
\bigg]
\\
&\quad+
(1-\alpha)\,
\mathbb E\bigg[
\left\| Y-f(X,V,\varepsilon_Y) \right\|
- \frac12 \left\| f(X,V,\varepsilon_Y) - f(X,V,\varepsilon_Y') \right\|
\bigg].
\end{align*}
By the definitions in \eqref{eq:loss_YX} and \eqref{eq:loss_YXZ}, the first expectation is \(\mathcal L_f^{Y\mid X}\) and the second is \(\mathcal L_f^{Y\mid X,Z}\). Hence
\[
\mathcal L_f^{\alpha\text{-mask}} = \alpha\,\mathcal L_f^{Y\mid X} + (1-\alpha)\,\mathcal L_f^{Y\mid X,Z}.
\]
\end{proof}

\vspace{0.1cm}

We now turn to Proposition~\ref{prop:predictiveness}, which lifts the interpolation identity of Lemma~\ref{lemma:masking} to the full second-step InvDIV objective. The key additional ingredient is Assumption~\ref{ass:MP3}, which ensures that the two components of the unmasked objective can be minimized simultaneously.

\begin{proof}[Proof of Proposition~\ref{prop:predictiveness}]

Let
\[
a_0
\coloneqq
\min_{\theta\in\Theta}\mathcal L^V(\theta),
\qquad
b_0
\coloneqq
\min_{\theta\in\Theta}\mathcal L^{Y\mid X,Z}(\theta).
\]
By Assumption~\ref{ass:MP3}, there exists a parameter value attaining both
minima simultaneously. Hence
\[
\min_{\theta\in\Theta}
\left\{
\mathcal L^V(\theta)
+
\mathcal L^{Y\mid X,Z}(\theta)
\right\}
=
a_0+b_0.
\]
Consequently, every \(\theta_0\in\Theta_0\) satisfies
\[
\mathcal L^V(\theta_0)=a_0,
\qquad
\mathcal L^{Y\mid X,Z}(\theta_0)=b_0.
\]

Fix \(\theta_0\in\Theta_0\) and \(\alpha\in(0,1)\). By optimality of
\(\widehat\theta_\alpha\),
\begin{align*}
&
\mathcal L^V(\widehat\theta_\alpha)
+
(1-\alpha)
\mathcal L^{Y\mid X,Z}(\widehat\theta_\alpha)
+
\alpha
\mathcal L^{Y\mid X}(\widehat\theta_\alpha)
\\
&\qquad\le
a_0
+
(1-\alpha)b_0
+
\alpha
\mathcal L^{Y\mid X}(\theta_0).
\end{align*}
Rearranging gives
\begin{align}
&
\left(
\mathcal L^V(\widehat\theta_\alpha)-a_0
\right)
+
(1-\alpha)
\left(
\mathcal L^{Y\mid X,Z}(\widehat\theta_\alpha)-b_0
\right)
\nonumber\\
&\qquad\le
\alpha
\left(
\mathcal L^{Y\mid X}(\theta_0)
-
\mathcal L^{Y\mid X}(\widehat\theta_\alpha)
\right).
\label{eq:prop-2-ineq}
\end{align}
The left-hand side is nonnegative. Therefore
\[
\mathcal L^{Y\mid X}(\widehat\theta_\alpha)
\le
\mathcal L^{Y\mid X}(\theta_0).
\]
Since \(\theta_0\in\Theta_0\) was arbitrary, this inequality holds for every
\(\theta_0\in\Theta_0\).

By Assumptions~\ref{ass:MP1}--\ref{ass:MP2},
\(\mathcal L^{Y\mid X}\) attains a finite minimum on \(\Theta\). Let
\[
c_0
\coloneqq
\min_{\theta\in\Theta}
\mathcal L^{Y\mid X}(\theta).
\]
Using
\(
\mathcal L^{Y\mid X}(\widehat\theta_\alpha)\ge c_0
\)
in \eqref{eq:prop-2-ineq} yields
\begin{align*}
0
&\le
\left(
\mathcal L^V(\widehat\theta_\alpha)-a_0
\right)
+
(1-\alpha)
\left(
\mathcal L^{Y\mid X,Z}(\widehat\theta_\alpha)-b_0
\right)
\\
&\le
\alpha
\left(
\mathcal L^{Y\mid X}(\theta_0)-c_0
\right).
\end{align*}
As \(\alpha\downarrow0\), the right-hand side converges to zero. Since both
terms on the left-hand side are nonnegative, it follows that
\[
\mathcal L^V(\widehat\theta_\alpha)\longrightarrow a_0,
\qquad
\mathcal L^{Y\mid X,Z}(\widehat\theta_\alpha)\longrightarrow b_0.
\]

Now let \(\alpha_n\downarrow0\). By compactness of \(\Theta\), there exists
a subsequence \(\alpha_{n_k}\) such that
\[
\widehat\theta_{\alpha_{n_k}}
\longrightarrow
\theta^\star
\]
for some \(\theta^\star\in\Theta\). By continuity,
\[
\mathcal L^V(\theta^\star)=a_0,
\qquad
\mathcal L^{Y\mid X,Z}(\theta^\star)=b_0.
\]
Hence
\[
\theta^\star\in\Theta_0,
\]
which proves~(i).

Finally, for every \(\theta_0\in\Theta_0\) we have already established
\[
\mathcal L^{Y\mid X}(\widehat\theta_\alpha)
\le
\mathcal L^{Y\mid X}(\theta_0).
\]
Taking limits along the subsequence and using continuity of
\(\mathcal L^{Y\mid X}\) gives
\[
\mathcal L^{Y\mid X}(\theta^\star)
\le
\mathcal L^{Y\mid X}(\theta_0),
\qquad
\forall\,\theta_0\in\Theta_0.
\]
Therefore
\[
\theta^\star
\in
\argmin_{\theta\in\Theta_0}
\mathcal L^{Y\mid X}(\theta),
\]
which proves~(ii).
\end{proof}

\section{Proofs of Section~\ref{sec:invariance_guarantees}} \label{app:theory_proofs}

We first establish the representation result, showing that the learned latent representation depends only on the environment-invariant noise \(\eta\). We then use this result to prove residual distribution invariance of the induced mean and quantile predictors. Finally, we establish a sufficient condition under which InvDIV outperforms population engression in terms of expected energy score.

The key argument behind Lemma~\ref{lemma:V_eta_general} is that, after composing the structural map \(g_0\) with the learned map \(\widetilde h\), \(P_{\mathrm{tr}}^Z\)-almost every environment \(z\) induces a monotone triangular transport from \(\eta\) to \(\widetilde V\). Since \(\widetilde V\) has the same distribution across these environments, uniqueness of the Knothe--Rosenblatt rearrangement implies that these transports coincide almost surely. Hence, \(\widetilde V\) can be written as a function of \(\eta\) alone.

\begin{proof}[Proof of Lemma~\ref{lemma:V_eta_general}]
Throughout the proof, we work under the training distribution \(P_{\mathrm{tr}}\).

For \(P_{\mathrm{tr}}^Z\)-almost every \(z\), define the measurable map
\[
T_z(u) \coloneqq \widetilde h(g_0(z,u),z), \qquad u\in\mathbb R^d,
\]
where \(g_0(z,u)=(g_1(z,u_1),\ldots,g_d(z,u_d))\). Since \(X=g_0(Z,\eta)\), we have
\[
\widetilde V=T_Z(\eta) \qquad P_{\mathrm{tr}}\text{-a.s.}
\]
By \(\eta\ind Z\),
\[
T_z(\eta) \eqdist \widetilde V\mid Z=z
\]
for \(P_{\mathrm{tr}}^Z\)-almost every \(z\).
Since \(\widetilde V\ind Z\), it follows that
\[
T_z(\eta)\sim P_{\mathrm{tr}}^{\widetilde V}
\qquad
\text{for }P_{\mathrm{tr}}^Z
\text{-almost every }z.
\]

We next verify that \(T_z\) is monotone triangular for \(P_{\mathrm{tr}}^Z\)-almost every \(z\). By Assumption~\ref{ass:M2}, the map
\[
x\mapsto\widetilde h(x,z)
\]
is monotone triangular for \(P_{\mathrm{tr}}^Z\)-almost every \(z\).
By Assumption~\ref{ass:D1}, each
\(g_j(z,\cdot)\) is strictly increasing
for \(P_{\mathrm{tr}}^Z\)-almost every \(z\).
Hence, \(g_0(z,\cdot)\) is a strictly increasing
diagonal map. Consequently,
\[
T_z(u)=\widetilde h(g_0(z,u),z)
\]
is strictly increasing triangular, and therefore
injective, with the same coordinate ordering
for \(P_{\mathrm{tr}}^Z\)-almost every \(z\).

By Assumption~\ref{ass:D2}, the distribution
of \(\eta\) is absolutely continuous.
Uniqueness of the Knothe--Rosenblatt rearrangement
then implies that a strictly increasing triangular
map transporting \(P_\eta\) to
\(P_{\mathrm{tr}}^{\widetilde V}\)
is unique \(P_\eta\)-almost surely.

Choose any \(z_0\) for which
\(T_{z_0}(\eta)\sim P_{\mathrm{tr}}^{\widetilde V}\)
and \(T_{z_0}\) is strictly increasing triangular.
Such a \(z_0\) exists since both properties hold
for \(P_{\mathrm{tr}}^Z\)-almost every \(z\).

By uniqueness of the Knothe--Rosenblatt
rearrangement,
\[
T_z(\eta)=T_{z_0}(\eta)
\qquad P_\eta\text{-a.s.},
\]
for \(P_{\mathrm{tr}}^Z\)-almost every \(z\).

Define
\[
\bar h(u)\coloneqq T_{z_0}(u),
\qquad u\in\mathbb R^d.
\]
Since \(\eta\ind Z\), integrating the preceding
a.s. equality over \(P_{\mathrm{tr}}^Z\)
yields
\[
\widetilde V=\bar h(\eta)
\qquad P_{\mathrm{tr}}\text{-a.s.}
\]
Measurability and injectivity of \(\bar h\)
follow from those of \(T_{z_0}\).
\end{proof}
\vspace{0.1cm}

We now use Lemma~\ref{lemma:V_eta_general}, together with Assumption~\ref{ass:M1} and
conditional outcome distribution matching, to show that the induced mean and quantile
predictors have invariant residual distributions. The key is to express their residuals solely as functions of the environment-invariant noise variables \((\eta,\xi)\).

\begin{proof}[Proof of Theorem~\ref{thm:invariance}]

We first establish invariance of the mean predictor \(\mu^*\). Let
\[
\widetilde V\coloneqq\widetilde h(X,Z),
\qquad
\widehat Y\coloneqq
\widetilde f(X,\widetilde V,\varepsilon_Y).
\]
Throughout the initial argument, conditional distributions and expectations are taken under \(P_{\mathrm{tr}}\). For \(P_{\mathrm{tr}}^{X,Z}\)-a.e. \((x,z)\), conditional outcome distribution matching,
\[
(\widehat Y\mid X=x,Z=z) \eqdist (Y\mid X=x,Z=z),
\]
implies
\begin{equation}\label{eq:expect_equal}
\mathbb E[\widehat Y\mid X=x,Z=z] = \mathbb E[Y\mid X=x,Z=z].
\end{equation}

By Assumption~\ref{ass:D1}, for \(P_{\mathrm{tr}}^Z\)-almost every \(z\), the map \(\eta\mapsto g_0(z,\eta)\) admits a measurable inverse. Since \(X=g_0(Z,\eta)\), it follows that \(\eta\) is a measurable function of \((X,Z)\) a.s. under the training structural model, and hence
\[
\sigma(X,Z)=\sigma(\eta,Z)
\]
modulo null sets.

Moreover, by Assumption~\ref{ass:M1},
\[
\widehat Y = m(X)+\psi(\widetilde V,\varepsilon_Y).
\]
By Lemma~\ref{lemma:V_eta_general}, \(\widetilde V=\bar h(\eta)\) a.s. under \(P_{\mathrm{tr}}\). Since \(\varepsilon_Y\) is independent of
\((\eta,Z)\), we obtain
\[
\begin{aligned}
\mathbb E[\widehat Y\mid X,Z] &=
\mathbb E[\widehat Y\mid\eta,Z]\\
&= m(X) + 
\mathbb E_{\varepsilon_Y} \!\left[ \psi(\bar h(\eta),\varepsilon_Y) \right].
\end{aligned}
\]

Combining these identities with \eqref{eq:expect_equal} yields
\begin{equation}\label{eq:mean_model_relation}
m(X) = f_0(X) +
\mathbb E_{\xi}\!\left[\zeta(\eta,\xi)\right] - \mathbb E_{\varepsilon_Y}
\!\left[ \psi\bigl(\bar h(\eta),\varepsilon_Y\bigr) \right]
\end{equation}
\(P_{\mathrm{tr}}\)-a.s.

Since \(\eta\) is a measurable function of \((X,Z)\) a.s., both sides of \eqref{eq:mean_model_relation} can be expressed as measurable functions of \((X,Z)\). By Assumption~\ref{ass:D3},
\[
P^{(X,Z)}\ll P_{\mathrm{tr}}^{(X,Z)} \qquad\text{for every }P\in\mathcal P.
\]
Therefore, \eqref{eq:mean_model_relation} also holds \(P\)-a.s. for every \(P\in\mathcal P\).

Recall that
\[
\mu^*(x) = m(x) + \mathbb E_{V_0,\varepsilon_Y}
\!\left[\psi(V_0,\varepsilon_Y)\right].
\]
Substituting \eqref{eq:mean_model_relation}, we obtain

\begin{equation}\label{eq:residuals_mu}
\begin{aligned}
R_\mu^* &\coloneqq Y-\mu^*(X)\\
&= \zeta(\eta,\xi) -\mathbb E_\xi[\zeta(\eta,\xi)]\\
&\quad+ \mathbb E_{\varepsilon_Y}
\!\left[ \psi(\bar h(\eta),\varepsilon_Y) \right]
-
\mathbb E_{V_0,\varepsilon_Y} \!\left[ \psi(V_0,\varepsilon_Y) \right].
\end{aligned}
\end{equation}

Thus, \(R_\mu^*\) is a measurable function of \((\eta,\xi)\) only. By the definition of \(\mathcal P\), environment shifts change only the distribution of \(Z\), while the joint distribution of \((\eta,\xi)\) remains fixed. Consequently, the distribution of \(R_\mu^*\) is the same under every \(P\in\mathcal P\). Hence, \(\mu^*\) is invariant in the sense of \eqref{eq:invariance_def}.

We next fix an arbitrary \(\tau\in(0,1)\) and consider the quantile predictor \(q_\tau^*\).  In the following calculations, quantiles involving \(\zeta(\eta,\xi)\) or \(\psi(\bar h(\eta),\varepsilon_Y)\) are taken over the distributions of \(\xi\) and \(\varepsilon_Y\), respectively, with \(\eta\) held fixed. For \(P_{\mathrm{tr}}^{(X,Z)}\)-almost every \((x,z)\), conditional outcome distribution matching implies
\begin{equation}\label{eq:quant_equal}
Q_\tau(\widehat Y\mid X=x,Z=z) = Q_\tau(Y\mid X=x,Z=z).
\end{equation}

By Assumption~\ref{ass:M1},
\[ 
\widehat Y = m(X)+\psi(\widetilde V,\varepsilon_Y).
\]
Hence, using the almost-sure equality of \(\sigma(X,Z)\) and \(\sigma(\eta,Z)\) established above, \(\widetilde V=\bar h(\eta)\) a.s., the independence of \(\varepsilon_Y\) from \((\eta,Z)\), and the location equivariance of quantiles, we obtain
\[
Q_\tau(\widehat Y\mid X,Z) = m(X) + Q_\tau
\!\left[ \psi(\bar h(\eta),\varepsilon_Y) \right].
\]

Similarly, the structural outcome model and the independence of \(\xi\) from \((\eta,Z)\) give
\[
Q_\tau(Y\mid X,Z) = f_0(X) + Q_\tau\!\left[\zeta(\eta,\xi)\right].
\]
Combining these expressions with \eqref{eq:quant_equal} yields
\begin{equation}\label{eq:quantile_model_relation}
m(X) = f_0(X) + Q_\tau\!\left[\zeta(\eta,\xi)\right] - Q_\tau
\!\left[ \psi\bigl(\bar h(\eta),\varepsilon_Y\bigr) \right]
\end{equation}
\(P_{\mathrm{tr}}\)-a.s.

Since both sides are measurable functions of \((X,Z)\), Assumption~\ref{ass:D3} implies that it also holds \(P^{(X,Z)}\)-a.s. for every \(P\in\mathcal P\).

Since
\[
q_\tau^*(x) = m(x) +
Q_\tau \!\left[ \psi(V_0,\varepsilon_Y) \right],
\]
substitution of \eqref{eq:quantile_model_relation} gives

\begin{equation}\label{eq:residuals_q}
\begin{aligned}
R_{q_\tau}^* &\coloneqq Y-q_\tau^*(X)\\
&= \zeta(\eta,\xi) -Q_\tau[\zeta(\eta,\xi)]\\
&\quad+ Q_\tau \!\left[ \psi(\bar h(\eta),\varepsilon_Y) \right] - Q_\tau \!\left[ \psi(V_0,\varepsilon_Y) \right].
\end{aligned}
\end{equation}

Thus, \(R_{q_\tau}^*\) is also a measurable function of \((\eta,\xi)\) only. Its distribution is therefore identical under every \(P\in\mathcal P\), proving that \(q_\tau^*\) is invariant. Since \(\tau\) was arbitrary, this proves invariance for every quantile level \(\tau\in(0,1)\).
\end{proof}

We now prove Proposition~\ref{prop:engression_comparison}. Additivity and mean-residual invariance ensure that InvDIV's expected energy score remains unchanged across admissible environments. We then compare the two methods by quantifying how far their predictive distributions are from the true test conditional distribution.

\begin{proof}[Proof of Proposition~\ref{prop:engression_comparison}]
We first show that InvDIV's expected energy score is invariant across
admissible environments. By Assumption~\ref{ass:M1},
\[
\widetilde Y(x)
=
m(x)+\psi(V_0,\varepsilon_Y),
\]
where the reference draw \(V_0\) and the exogenous noise
\(\varepsilon_Y\) are independent of the observed data.
Define
\[
\nu
\coloneqq
\psi(V_0,\varepsilon_Y)
-
\mathbb E\!\left[\psi(V_0,\varepsilon_Y)\right].
\]
The definition of the predictive mean gives
\(
\mu^*(x) = m(x) + \mathbb E\!\left[\psi(V_0,\varepsilon_Y)\right],
\)
and hence
\[
\widetilde Y(x)=\mu^*(x)+\nu.
\]
The distribution of \(\nu\) does not depend on \(x\).
Therefore, for an independent copy \(\nu'\),
\[
S\!\left(\Pi^{Y\mid X=x},y\right)
=
\frac12\mathbb E|\nu-\nu'|
-
\mathbb E\left|\nu-\bigl(y-\mu^*(x)\bigr)\right|.
\]
Thus, the score is a fixed measurable function of the residual
\(y-\mu^*(x)\). By Theorem~\ref{thm:invariance},
\(
P^{Y-\mu^*(X)} = P_{\mathrm{tr}}^{Y-\mu^*(X)}.
\)
Using the assumed integrability and the definition of the training
loss in \eqref{eq:loss_YX}, we obtain
\begin{equation}\label{eq:engression_comparison_inv_score}
\mathbb E_P\!\left[S\!\left(\Pi^{Y\mid X},Y\right)\right]
=
\mathbb E_{P_{\mathrm{tr}}}\!\left[
S\!\left(\Pi^{Y\mid X},Y\right)
\right]
=
-\mathcal L_{\widetilde f}^{Y\mid X}.
\end{equation}
Next, under \(P\), the structural outcome equation and
\(\varepsilon\ind X\) imply
\[
(Y\mid X=x)
\eqdist
f_0(x)+\varepsilon \quad
\text{for }P^X\text{-a.e. }x.
\]
Let \(\varepsilon'\) and \(\varepsilon''\) be independent copies of
\(\varepsilon\), independent also of the observed outcome noise.
Conditional on \(X=x\), the expected score of the true conditional
distribution is
\[
\begin{aligned}
\mathbb E_P\!\left[
S\!\left(P^{Y\mid X=x},Y\right)\mid X=x
\right]
&=
\frac12\mathbb E|\varepsilon'-\varepsilon''|
-
\mathbb E|\varepsilon'-\varepsilon|\\
&=
-\frac12\mathbb E|\varepsilon-\varepsilon'|.
\end{aligned}
\]
Since the marginal distribution of \(\varepsilon\) is unchanged
across \(\mathcal P\), integration over \(P^X\) yields
\begin{equation}\label{eq:engression_comparison_opt_score}
\mathbb E_P\!\left[
S\!\left(P^{Y\mid X},Y\right)
\right]
=
-\frac12\mathbb E|\varepsilon-\varepsilon'|.
\end{equation}

We now relate engression's expected score to the energy distance.
For distributions \(Q_1,Q_2\) with finite first moments, let
\(U,U'\sim Q_1\) and \(T,T'\sim Q_2\) be mutually independent.
By the definition of \(S\),
\[
\int S(Q_1,y)\,Q_2(dy)
=
\frac12\mathbb E|U-U'|-\mathbb E|U-T|,
\]
whereas
\[
\int S(Q_2,y)\,Q_2(dy)
=
-\frac12\mathbb E|T-T'|.
\]
Subtracting gives
\[
\begin{aligned}
\int\bigl[S(Q_2,y)-S(Q_1,y)\bigr]\,Q_2(dy)
&=
\mathbb E|U-T|
-\frac12\mathbb E|U-U'|
-\frac12\mathbb E|T-T'|\\
&=
\frac12\mathcal E(Q_1,Q_2).
\end{aligned}
\]

Apply this identity at each relevant \(x\), with
\[
Q_1=P_{\mathrm{tr}}^{Y\mid X=x},
\qquad
Q_2=P^{Y\mid X=x}.
\]
Assumption~\ref{ass:D3} ensures that the training conditional distribution is well-defined for \(P^X\)-a.e. \(x\).
Integrating over \(P^X\) gives
\[
\begin{aligned}
&\mathbb E_P\!\left[
S\!\left(P^{Y\mid X},Y\right)
-
S\!\left(P_{\mathrm{tr}}^{Y\mid X},Y\right)
\right]\\
&\qquad=
\frac12\int
\mathcal E\!\left(
P_{\mathrm{tr}}^{Y\mid X=x},
P^{Y\mid X=x}
\right)\,P^X(dx).
\end{aligned}
\]
Together with \eqref{eq:engression_comparison_opt_score},
this implies
\[
\begin{aligned}
\mathbb E_P\!\left[
S\!\left(P_{\mathrm{tr}}^{Y\mid X},Y\right)
\right]
={}&
-\frac12\mathbb E|\varepsilon-\varepsilon'|\\
&-
\frac12\int
\mathcal E\!\left(
P_{\mathrm{tr}}^{Y\mid X=x},
P^{Y\mid X=x}
\right)\,P^X(dx).
\end{aligned}
\]

Finally, subtracting this expression from
\eqref{eq:engression_comparison_inv_score} yields
\[
\begin{aligned}
&\mathbb E_P\!\left[
S\!\left(\Pi^{Y\mid X},Y\right)
-
S\!\left(P_{\mathrm{tr}}^{Y\mid X},Y\right)
\right]\\
&\qquad=
\frac12\int
\mathcal E\!\left(
P_{\mathrm{tr}}^{Y\mid X=x},
P^{Y\mid X=x}
\right)\,P^X(dx)
-
\left(
\mathcal L_{\widetilde f}^{Y\mid X}
-\frac12\mathbb E|\varepsilon-\varepsilon'|
\right).
\end{aligned}
\]
The assumed inequality makes the right-hand side strictly positive.
Therefore,
\[
\mathbb E_P\!\left[
S\!\left(\Pi^{Y\mid X},Y\right)
\right]
>
\mathbb E_P\!\left[
S\!\left(P_{\mathrm{tr}}^{Y\mid X},Y\right)
\right],
\]
as claimed.
\end{proof}

\section{Sensitivity to the Masking Probability}\label{app:alpha}

\begin{figure}[!ht]
    \begin{minipage}{0.48\textwidth}
        \centering
        \includegraphics[width=1.0\textwidth,height=0.8\textheight,keepaspectratio]{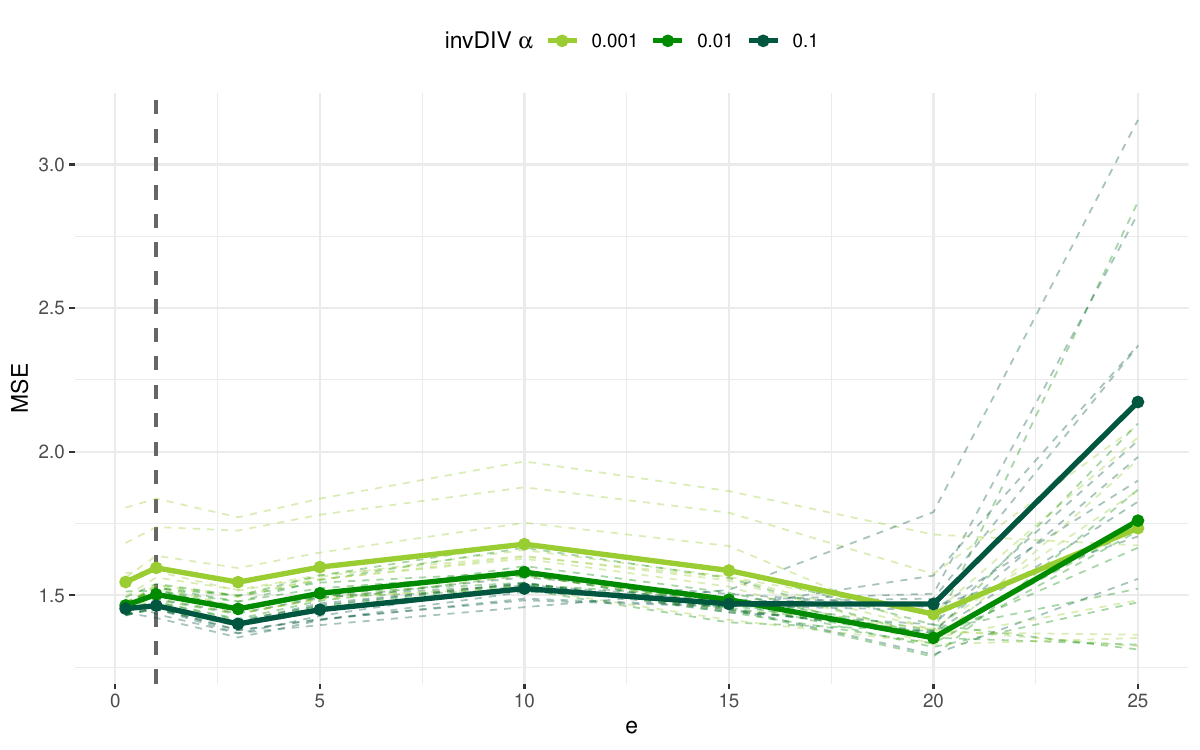}
        \caption{(S1) MSE of InvDIV for \(\alpha\in\{0.001,0.01,0.1\}\). The dashed vertical line marks \(e_{\mathrm{tr}}=1\).}
        \label{fig:s1_alpha}
    \end{minipage}
    \hfill
    \begin{minipage}{0.48\textwidth}
        \centering
        \includegraphics[width=1.0\textwidth,height=0.8\textheight,keepaspectratio]{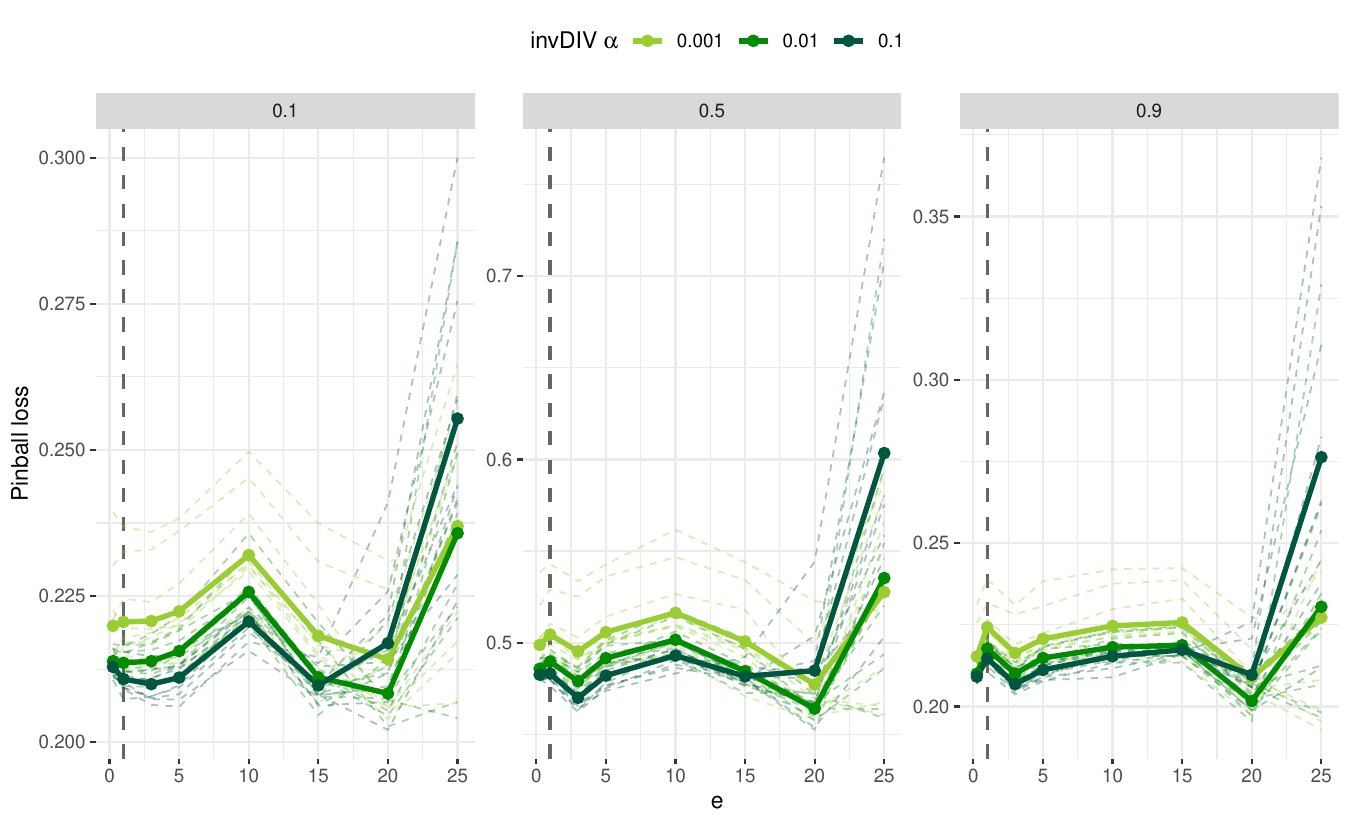}
        \caption{(S1) Pinball loss of InvDIV for \(\alpha\in\{0.001,0.01,0.1\}\). The dashed vertical line marks \(e_{\mathrm{tr}}=1\).}
        \label{fig:s1_alpha_pinball}
    \end{minipage}
\end{figure}

\begin{figure}[!ht]
    \begin{minipage}{0.48\textwidth}
        \centering
        \includegraphics[width=1.0\textwidth,height=0.8\textheight,keepaspectratio]{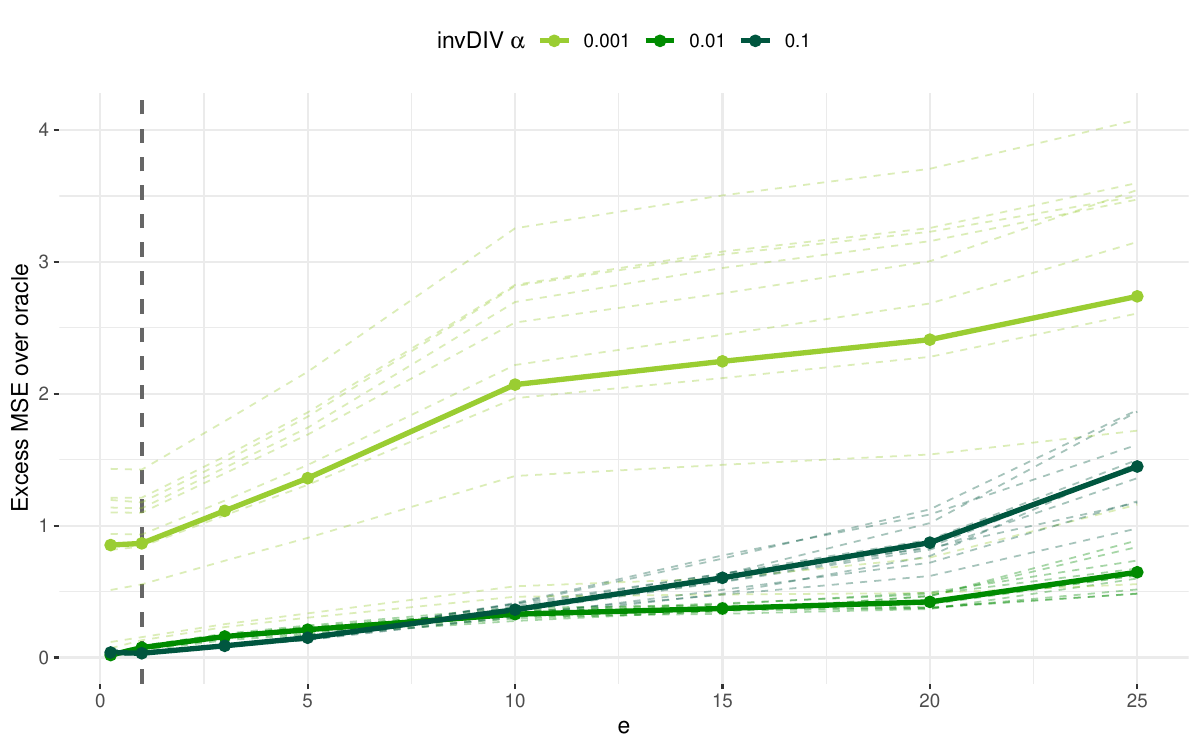}
        \caption{(S2) Excess MSE of InvDIV with the unrestricted outcome generator for \(\alpha\in\{0.001,0.01,0.1\}\), relative to the environment-specific oracle. The dashed vertical line marks \(e_{\mathrm{tr}}=1\).}
        \label{fig:s2_alpha}
    \end{minipage}
    \hfill
    \begin{minipage}{0.48\textwidth}
        \centering
        \includegraphics[width=1.0\textwidth,height=0.8\textheight,keepaspectratio]{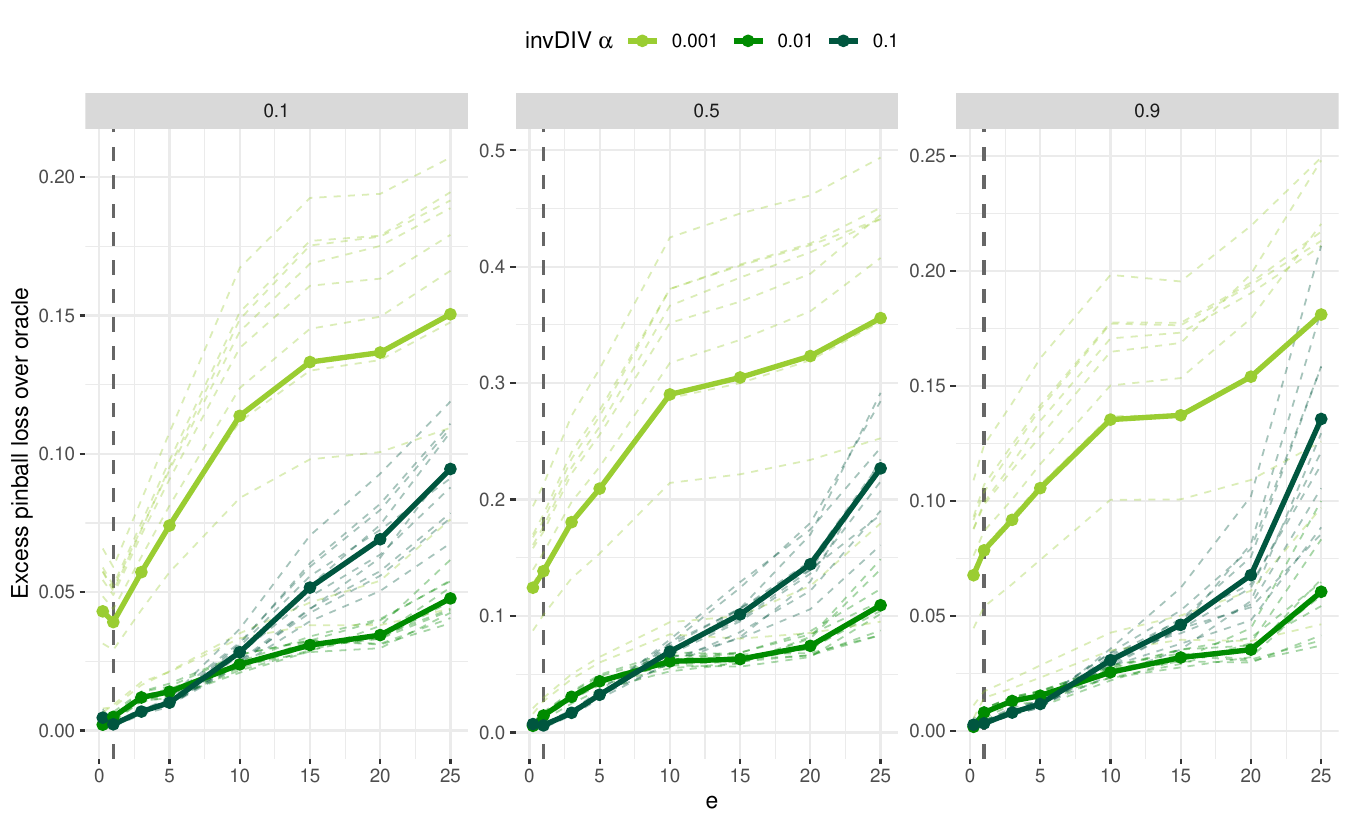}
        \caption{(S2) Excess pinball loss of InvDIV with the unrestricted outcome generator for \(\alpha\in\{0.001,0.01,0.1\}\), relative to the environment-specific oracle. The dashed vertical line marks \(e_{\mathrm{tr}}=1\).}
        \label{fig:s2_alpha_pinball}
    \end{minipage}
\end{figure}

\begin{figure}[!ht]
    \begin{minipage}{0.48\textwidth}
        \centering
        \includegraphics[width=1.0\textwidth,height=0.8\textheight,keepaspectratio]{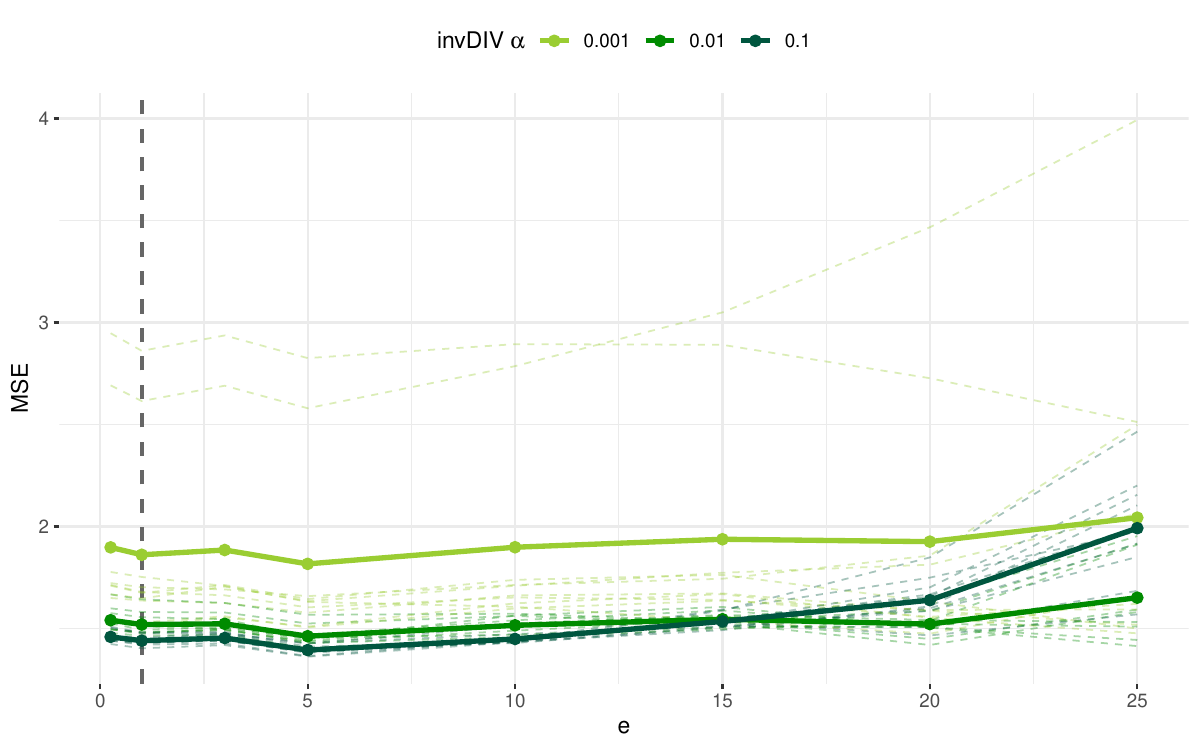}
        \caption{(S3) MSE of InvDIV for \(\alpha\in\{0.001,0.01,0.1\}\). The dashed vertical line marks \(e_{\mathrm{tr}}=1\).}
        \label{fig:s3_alpha}
    \end{minipage}
    \hfill
    \begin{minipage}{0.48\textwidth}
        \centering
        \includegraphics[width=1.0\textwidth,height=0.8\textheight,keepaspectratio]{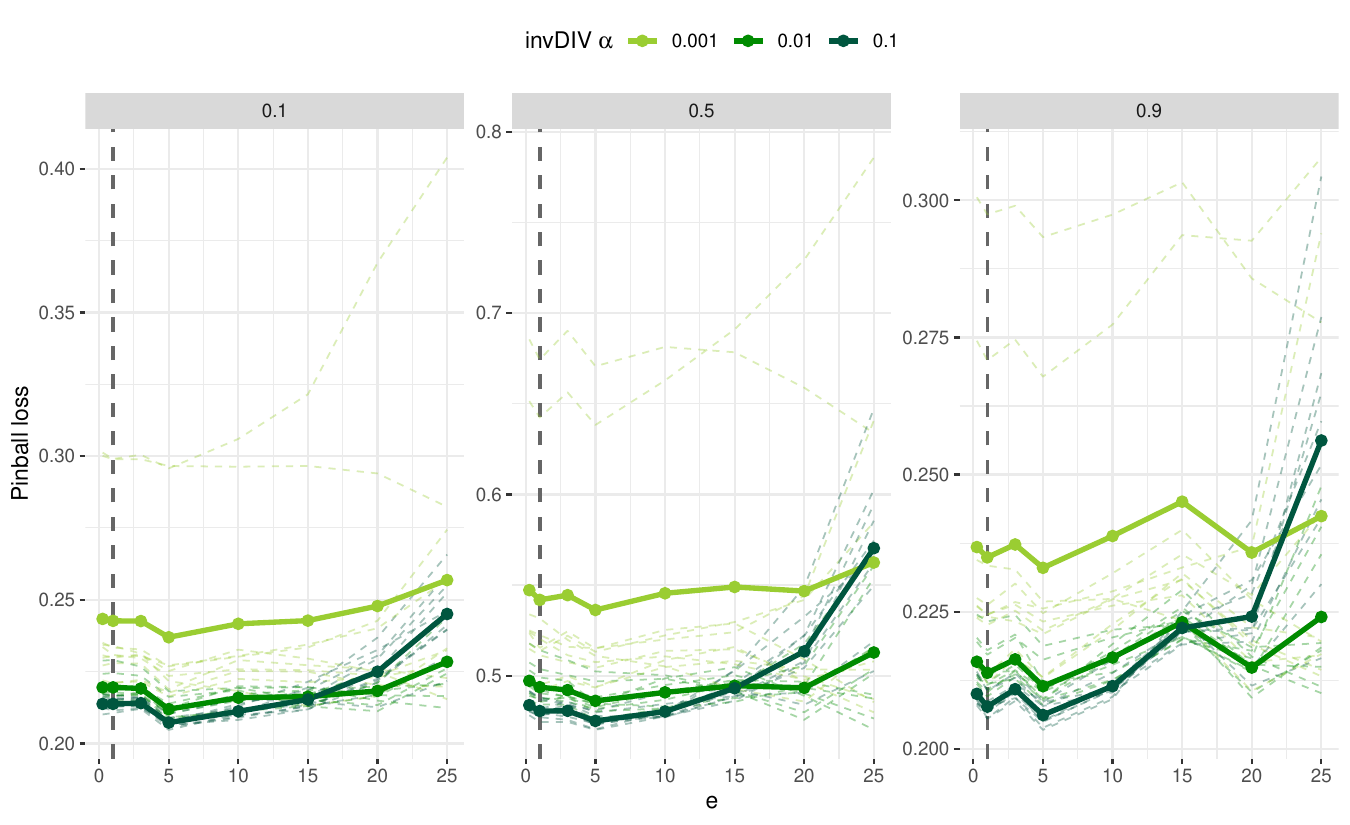}
        \caption{(S3) Pinball loss of InvDIV for \(\alpha\in\{0.001,0.01,0.1\}\). The dashed vertical line marks \(e_{\mathrm{tr}}=1\).}
        \label{fig:s3_alpha_pinball}
    \end{minipage}
\end{figure}

\begin{figure}[!ht]
    \begin{minipage}{0.48\textwidth}
        \centering
        \includegraphics[width=1.0\textwidth,height=0.8\textheight,keepaspectratio]{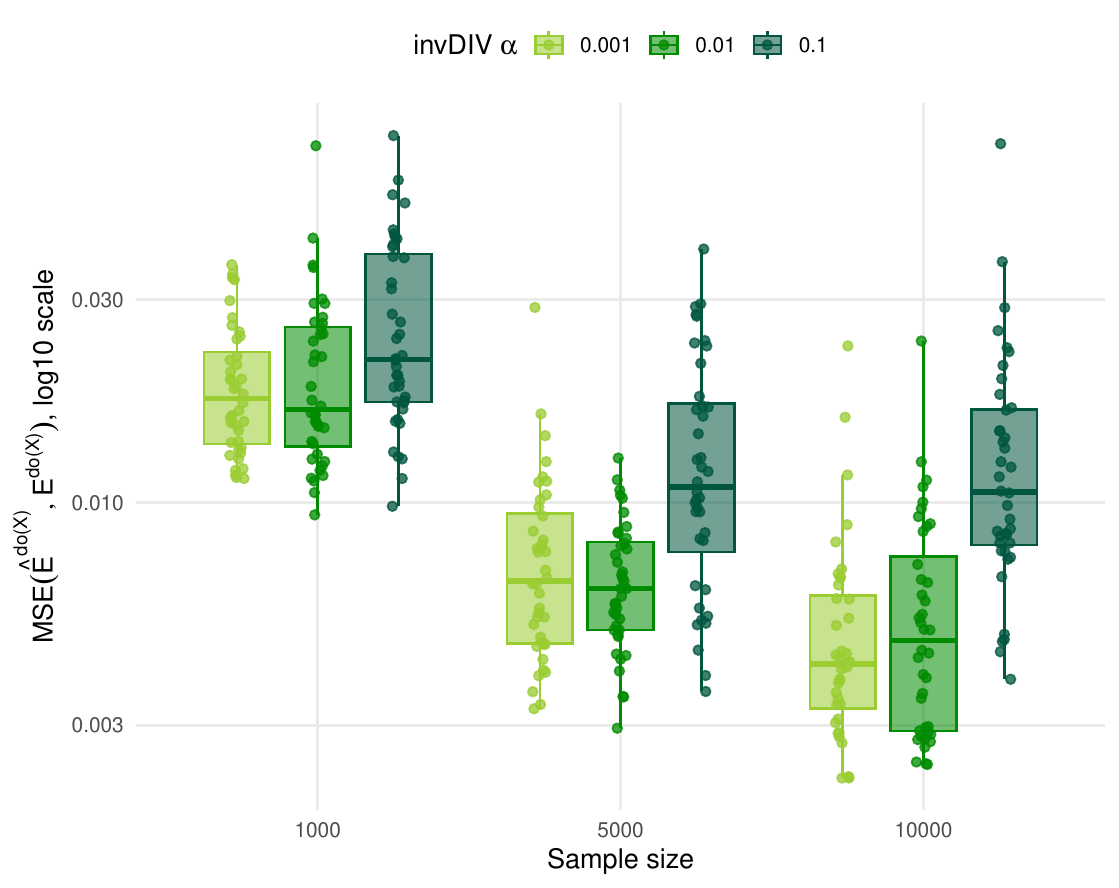}
        \caption{(S4) Estimation error of the interventional mean function for InvDIV with \(\alpha\in\{0.001,0.01,0.1\}\), over 40 runs.}
        \label{fig:s4_mean_alpha}
    \end{minipage}
    \hfill
    \begin{minipage}{0.48\textwidth}
        \centering
        \includegraphics[width=1.0\textwidth,height=0.8\textheight,keepaspectratio]{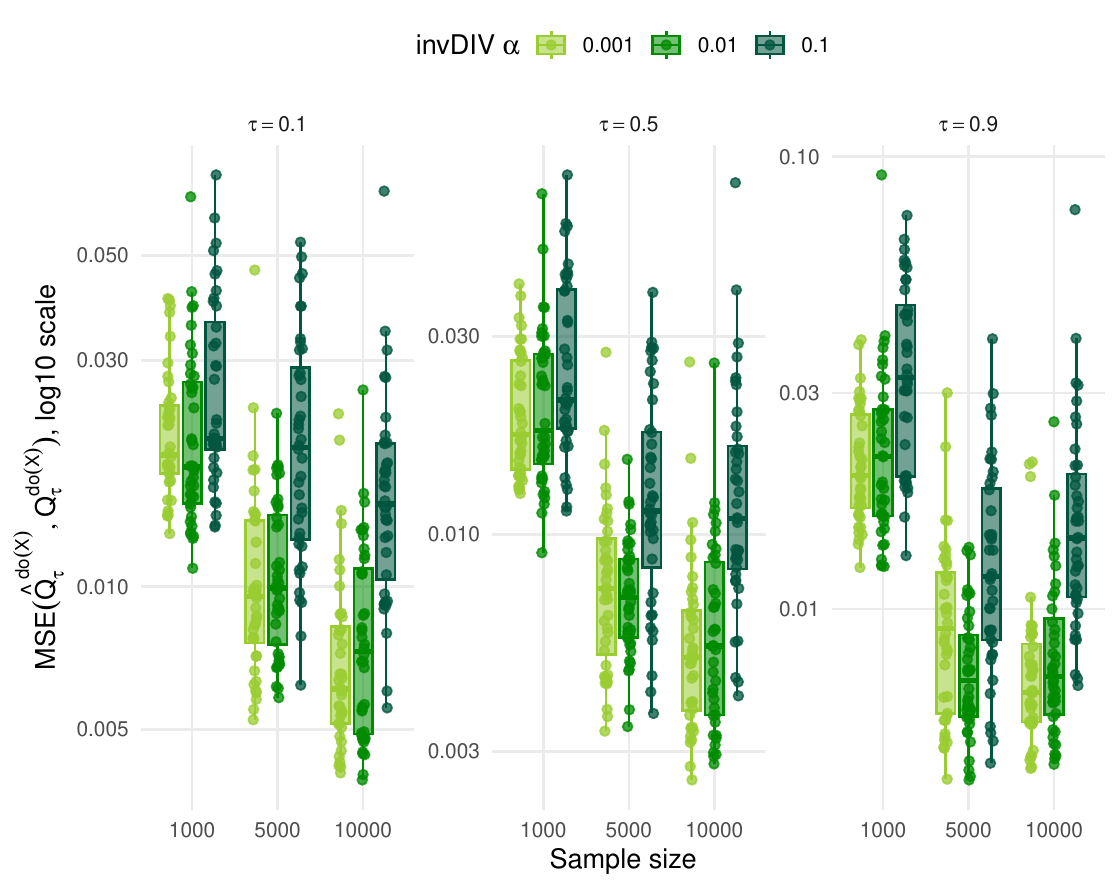}
        \caption{(S4) Estimation error of the interventional quantile functions (\(\tau\in\{0.1,0.5,0.9\}\)) for InvDIV with \(\alpha\in\{0.001,0.01,0.1\}\), over 40 runs.}
        \label{fig:s4_quantile_alpha}
    \end{minipage}
\end{figure}

We refit InvDIV in (S1)--(S4) with \(\alpha\in\{0.001,0.01,0.1\}\), keeping all other settings as in Section~\ref{sec:experiments}. Figures~\ref{fig:s1_alpha}--\ref{fig:s3_alpha_pinball} show the results. For \(\alpha\in\{0.01,0.1\}\), the risks are similar for moderate shifts in all three settings; under strong shifts, \(\alpha=0.1\) has a higher risk in (S1) and (S3), in line with Lemma~\ref{lemma:masking}, since a larger \(\alpha\) puts more weight on the engression loss \(\mathcal L^{Y\mid X}\), which is not invariant. For \(\alpha=0.001\), the risk is higher than for \(\alpha=0.01\) in nearly all environments. In the population, any \(\alpha>0\) suffices, but in finite samples the masking constraint seems too weak to prevent the representation from absorbing information on \(X\) that should be explained by \(f\). For every value of \(\alpha\), InvDIV remains below engression under the strongest shift (cf.\ Figures~\ref{fig:s1_mse}--\ref{fig:mlpq10_mse}). In (S4), we report the estimation error of the interventional mean and quantile functions for the same values of \(\alpha\) (Figures~\ref{fig:s4_mean_alpha} and \ref{fig:s4_quantile_alpha}). Here, \(\alpha=0.001\) and \(\alpha=0.01\) perform similarly across all sample sizes, while \(\alpha=0.1\) leads to larger errors, in particular for the larger sample sizes. Overall, these results support \(\alpha=0.01\) as used in the main experiments.

\end{document}

%% file: commands.tex
\DeclareMathOperator*{\argmin}{arg\,min}

\newcommand\eqdist{\stackrel{\mathclap{\normalfont\mbox{\scriptsize\textit{d}}}}{=}}

\def\supp{\mathrm{supp}}

\def\norm{\mathrm{N}}

\def\Pint{P_Y^{\mathrm{do}(X \coloneqq x)}}